\documentclass[aps,prl,floatfix,twocolumn,reprint,amsmath,amssymb,superscriptaddress]{revtex4-1}

\usepackage{bm}
\usepackage{times}
\usepackage{graphicx}
\usepackage{color}
\usepackage{dcolumn}
\usepackage[colorlinks=true, letterpaper=true, pdfstartview=FitV, linkcolor=blue, citecolor=blue, urlcolor=blue]{hyperref}
\usepackage{appendix}
\usepackage[normalem]{ulem}
\usepackage{soul}
\usepackage{makecell} 
\usepackage[figuresright]{rotating} 
\usepackage{amsmath,amssymb,booktabs,tabularx,array,multirow}
\begin{document}
	
	\title{Layer-Number Control of Magnetic Class and Electric Polarization in Layered Magnetoelectrics}
	
	\author{Xiaodong Zhou}
\address{School of Physical Science and Technology, Tiangong University, Tianjin 300387, China}	
\address{Institute of Quantum Materials and Devices, School of Electronic and Information Engineering, \\ Tiangong University, Tianjin 300387, China}

\author{Wenhong Wang}	 
\email{wenhongwang@tiangong.edu.cn}	 
\address{Institute of Quantum Materials and Devices, School of Electronic and Information Engineering, \\ Tiangong University, Tianjin 300387, China}

	\author{Wanxiang Feng}
\email{wxfeng@bit.edu.cn}
\affiliation{Key Lab of Advanced Optoelectronic Quantum Architecture and Measurement (MOE), Beijing Key Lab of Nanophotonics and Ultrafine Optoelectronic Systems, and School of Physics, Beijing Institute of Technology, Beijing, 100081, China \\
and International Center for Quantum Materials, Beijing Institute of Technology, Zhuhai, 519000, China}

	
	\date{\today}

\begin{abstract}
Layer number is a powerful, atomically precise control parameter in layered materials, enabling systematic tuning of electronic, magnetic, and structural properties. We establish a finite-stack symmetry criterion showing how thickness programs unconventional compensated magnetism and electric polarization, and when their evolutions must decouple or can be locked together. In the nonrelativistic limit, the spin texture is constrained by the spin group of a finite stack, whereas macroscopic polarization is constrained by its retained spatial symmetries. With spin-orbit coupling, the allowed polarization is instead governed by the magnetic point group of the chosen spin configuration. Combining symmetry analysis with first-principles calculations, we identify distinct thickness responses in which the magnetic class changes while the polarization constraints remain fixed, the polar channel changes within an unchanged magnetic class, or both evolve simultaneously, and we confirm each scenario in experimentally realized layered magnets. Our results establish finite-stack symmetry as a practical route to thickness-programmable magnetoelectric functionality for ultrathin spintronic and multiferroic devices.
\end{abstract}

\maketitle

\begin{figure*}[tp]
    \centering
    \includegraphics[width=1.5\columnwidth]{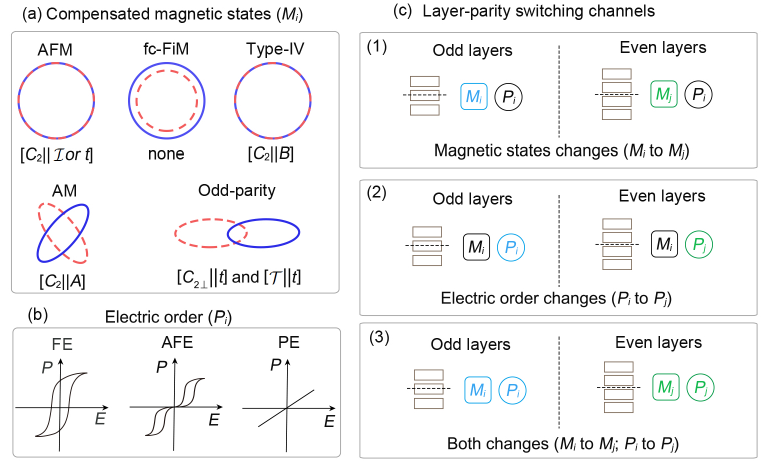}
    \caption{\label{fig1}Thickness-dependent selection of unconventional magnetism and polar order. (a) Compensated magnetic states classified by spin symmetry and electronic filling. Here, $\mathcal{T}$ is time-reversal, $\mathcal{P}$ is space inversion, $A$ is real-space rotation or mirror, and $B\in{C_{2z} \ \textrm{or} \ M_{z}}$. (b) Schematic electric-field responses of ferroelectric, antiferroelectric, and paraelectric states. (c) Magnetic-class selection at preserved polar symmetry, polar-symmetry selection within an unchanged magnetic class, and concurrent selection of both.}
\end{figure*}

Antiferromagnets (AFMs) are attractive for spintronics because their compensated order suppresses stray fields while enabling ultrafast dynamics, but the same compensation also hinders electrical readout and control~\cite{Baltz2018}. Symmetry-based classifications have recently broadened the notion of compensated magnetism beyond conventional AFMs to filling-compensated ferrimagnets (fc-FiMs), altermagnets (AMs), type-IV magnets, and odd-parity magnets [Fig.~\ref{fig1}(a)]~\cite{L-Bai2024,ZZ-Guo2025,XB-Chen2025,Jungwirth2026,L-Bai2025}. Although all have vanishing net magnetization, they host distinct spin-split band structures and responses dictated by their spin-space symmetries~\cite{JQ-Feng2024,CC-Liu2025,JQ-Feng2025,ZZ-Guo2026,XD-Zhou2021,Smejkal2022a,Smejkal2022b,XD-Zhou2024,HY-Ma2021,RW-Zhang2024,L-Bai2025,M-Tian2026,Hellenes2023,SP-Huang2026,Q-Song2025}. Coupling such unconventional compensated magnetism to polar degrees of freedom [Fig.~\ref{fig1}(b)] is especially appealing for realizing electrically controllable multiferroic functionalities~\cite{YK-Weng2016,XG-Liu2020,W-Sun2025,MQ-Gu2025,YQ-Zhu2025,XK-Duan2025,Matsuda2025,W-Zhao2026a}.

A key subtlety is that electronic spin states and macroscopic polarization are constrained by different parts of the symmetry. In the absence of spin-orbit coupling (SOC), Bloch-state spins transform under the full spin group (spin rotations combined with spatial operations), whereas the polarization $\bm P$ is a time-even polar vector that transforms only under the spatial part of each operation. With SOC, magnetic orientation becomes symmetry-relevant and can further constrain which components of $\bm P$ are allowed~\cite{HJ-Xiang2011,HJ-Xiang2013,JJ-Zhang2018,WT-Guo2026,XH-Tu2026,CW-Xie2026}. This separation raises a basic question: can a single structural knob switch the magnetic class, the allowed polar response, or both?

Layer number provides such an intrinsic knob in van der Waals and other layered magnets~\cite{J-Xiao2020,SQ-Yang2021,Meier2026}. Changing thickness modifies which layer-reversing or layer-exchanging operations remain compatible with the stacking registry and magnetic order in a finite slab, thereby altering the spin-group constraints that define the magnetic class. In contrast, the constraints on $\bm P$ track only the retained spatial operations (and, with SOC, the associated magnetic point group). Consequently, layer number can (i) select different magnetic classes while leaving the polarization selection rules unchanged, (ii) modify the allowed polarization within a fixed magnetic class, or (iii) drive simultaneous changes of both [Fig.~\ref{fig1}(c)].

Here we establish finite-stack symmetry as a general basis for thickness-dependent unconventional magnetism and polarization. Combining group-theory analysis with first-principles calculations, we identify all three layer-number responses in representative systems: CoTeMoO$_6$ exhibits odd-even alternation between $d$-wave altermagnetism and filling-compensated ferrimagnetism while preserving the same polarization constraints; helical CrI$_2$ retains its $p$-wave magnetic class while multilayer stacking opens an out-of-plane polar channel; (C$_2$H$_5$NH$_3$)$_2$[MnCl$_4$] shows concurrent odd-even selection between antipolar altermagnetism and polar type-IV magnetism. We further construct an antichiral LiCrO$_2$-derived model that reveals layer-parity selection of spin components with distinct momentum parities, together with chirality-induced polarization. These results suggest an atomically programmable route to engineer compensated spin textures and magnetoelectric responses in thin-film heterostructures, where the layer number can serve as a device parameter or state variable. The ability to switch magnetic class and polar functionality by thickness may enable electrically assisted readout and control schemes for next-generation spintronics and multiferroic nanoelectronics.

\textit{Symmetry mechanism of layer-number selection.---}We formulate layer-number control in terms of the symmetries of a finite stack. The symmetry operations of an \(N\)-layer slab cut along \(z\) must preserve the slab boundaries as a set. The resulting symmetry group is defined as
\begin{equation}
G_N=\{\,g\vert\, g(\Omega_N)=\Omega_N\,\},
\label{eq:GN_def}
\end{equation}
where $\Omega_N$ denotes the atomic structure and, where applicable, the magnetic configuration of the slab (after relaxation if allowed). In layered materials, the key thickness sensitivity comes from operations that reverse the stacking direction (mirrors, twofold rotations, or inversion possibly combined with a translation). Such ``layer-reversing'' operations map the $j$th layer from the bottom onto the $j$th layer from the top, corresponding to $j \rightarrow N+1-j$. For odd $N$, the central layer $j=(N+1)/2$ maps onto itself, whereas for even $N$, all layers are exchanged in pairs. Whether the corresponding operation belongs to $G_N$ therefore depends on the stacking registry and magnetic pattern, leading to distinct symmetry constraints in odd and even stacks.

Magnetic classes are governed by the symmetries of electronic spin states. Without SOC, the relevant object is the spin group, whose elements combine a spin rotation $U$ with a spatial operation $g=\{R\vert t\}$. The resulting unitary and antiunitary constraints on the energies of symmetry-related Bloch states are
\begin{align}
\bigl[U\Vert g\bigr]E(\bm k,\bm s)&=E(R\bm k,U\bm s),\label{eq:spin_constraint_unitary}\\
\bigl[U\mathcal T\Vert g\bigr]E(\bm k,\bm s)&=E(-R\bm k,-U\bm s),\label{eq:spin_constraint_antiunitary}
\end{align}
where $E(\bm k,\bm s)$ denotes the band energy as a function of crystal momentum $\bm k$ and spin expectation value $\bm s$, and $\mathcal T$ is time reversal. Changing $N$ modifies the allowed set of operations in $G_N$ and hence the spin-group constraints: depending on whether opposite-spin sublattices remain related by spin-exchanging symmetries, the slab can realize an AM with symmetry-related splitting at inequivalent momenta~\cite{Smejkal2022a,Smejkal2022b,XD-Zhou2024}, a type-IV 2D magnet with full-zone spin degeneracy~\cite{L-Bai2025,M-Tian2026}, or a filling-compensated ferrimagnet when compensation is not symmetry enforced~\cite{JQ-Feng2024,CC-Liu2025,JQ-Feng2025,ZZ-Guo2026}. For noncollinear orders, the thickness-dependent spin-space symmetries can further select which spin components are symmetry allowed and whether they are even or odd under $\bm k\to-\bm k$~\cite{Hellenes2023,SP-Huang2026,Q-Song2025}.

Polar responses follow a different symmetry constraint. The macroscopic polarization is a time-even polar vector, so every retained point operation $R$ in the (magnetic) point group requires $\bm P=R\bm P$; in particular, inversion forbids a spontaneous $\bm P$. With SOC, independent spin rotations are no longer symmetries, and the constraints on $\bm P$ are set by the magnetic point group of the specified spin configuration. Because the spin-group constraints on bands and the point-group constraints on $\bm P$ need not evolve in tandem, varying $N$ can change the magnetic class alone, the allowed polarization alone, or both [Fig.~\ref{fig1}(c)]. The examples below illustrate all three possibilities and distinguish recurring odd-even behavior from stacking-enabled responses that persist for multilayers of either parity.

\begin{figure}[tbp]
    \centering
    \includegraphics[width=0.8\columnwidth]{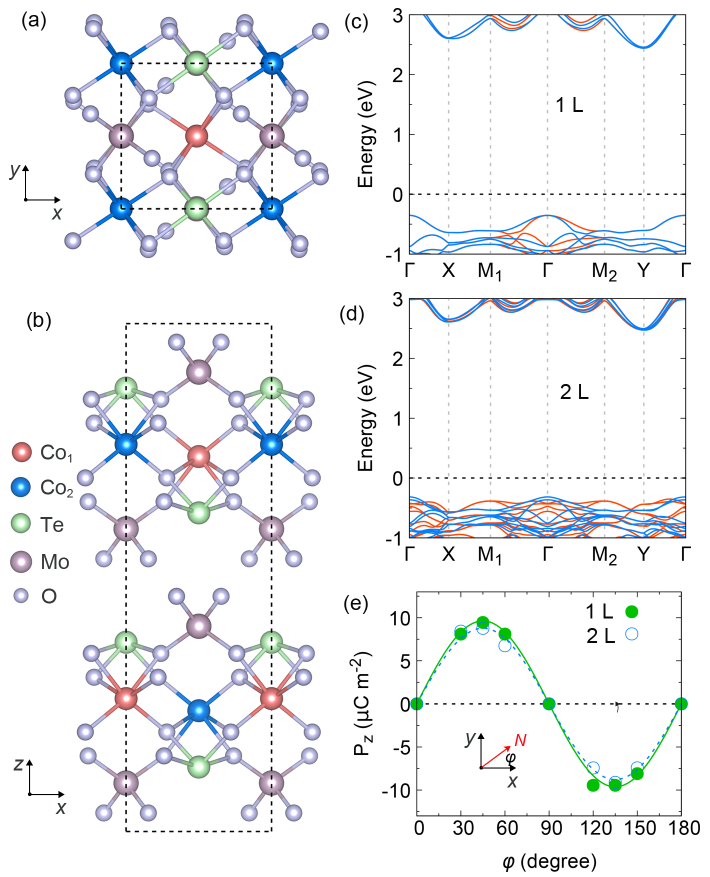}
    \caption{\label{fig2}Odd--even layer-number selection of magnetic classes at fixed polar symmetry in CoTeMoO$_6$. (a)-(b) Top and side views of the bulk antiferromagnetic structure, with red and blue Co atoms representing antiparallel magnetic moments. (c)-(d) Nonrelativistic spin-resolved band structures of the monolayer $d$-wave altermagnet and bilayer filling-compensated ferrimagnet, respectively. (e) SOC-induced out-of-plane polarization $P_z$ as a function of the in-plane N\'eel-vector angle $\varphi$, exhibiting a common $\sin2\varphi$ dependence.}
\end{figure}

\textit{Layer-number selection of magnetic class at fixed polar symmetry.---}Bulk CoTeMoO$_6$~\cite{Pal2022,SK-Zeng2024,Dhital2025,Y-Li2025PRB,ZY-Zhang2025,Dhital2025,Wilson2025} crystallizes in the chiral, nonpolar orthorhombic space group $P2_12_12$ and exhibits antiferromagnetic order with predominantly $b$-axis Co moments, a small transverse canting along the $a$ axis, and a propagation vector $\bm q=(0,0,\frac12)$ [see Supplemental Fig.~\textcolor{blue}{S1}(a)]~\cite{SuppMater}. In the collinear limit [Fig.~\ref{fig2}(a) and \ref{fig2}(b)], the spin-inverting translation $[\mathcal T\Vert t_z]$ and the spin-only symmetry $[C_2\mathcal T\Vert 1]$ jointly enforce $E(\bm k,s)=E(\bm k,-s)$ throughout the Brillouin zone, identifying the bulk as a conventional antiferromagnet. Introducing spin canting removes this full-zone spin-degeneracy protection. The resulting coplanar magnetic structure retains $[C_{2z}\Vert t_z]$ and $[\mathcal T\Vert t_z]$, which forbid the in-plane spin components while allowing an out-of-plane component satisfying $s_z(\bm k)=-s_z(-\bm k)$. The canted bulk thus permits odd-in-$\bm k$ spin polarization. Spin-resolved band calculations in Supplemental Fig.~\textcolor{blue}{S1}(b) and Fig.~\textcolor{blue}{S1}(c) confirm the conventional antiferromagnetic character of the collinear configuration and reveal $p$-wave spin splitting in the canted configuration.

We now turn to few-layer CoTeMoO$_6$ derived from the native bulk stacking, focusing on the collinear magnetic configuration (spin-canting effects are discussed in Supplemental Fig.~\textcolor{blue}{S2}). Exfoliation removes the out-of-plane translation $t_z$ that protects spin degeneracy in the bulk. For odd-layer slabs, the opposite-spin sublattices remain related by the spin-group symmetries $[C_2\Vert C_{2x}t_{xy}]$ and $[C_2\Vert C_{2y}t_{xy}]$, identifying the odd-$N$ state as a $d$-wave altermagnet [Fig.~\ref{fig2}(c)]. In contrast, for even-layer slabs the native stacking removes the symmetries that exchange opposite-spin sublattices. A collinear configuration can then be filling compensated without being symmetry enforced, i.e., a filling-compensated ferrimagnet [Fig.~\ref{fig2}(d)]. Thus, the layer number (odd vs even) selects between altermagnetism and fully compensated ferrimagnetism by altering the symmetries relating opposite-spin sublattices.

Importantly, despite their distinct spin-group symmetries, both odd- and even-layer CoTeMoO$_6$ retain the same nonpolar layer group $p2_12_12$, and neither permits macroscopic polarization without SOC. Upon including SOC, odd- and even-layer slabs obey the same spatial constraints on polarization for a given spin orientation. For an in-plane N\'eel vector $\bm L=L_0(\cos\varphi,\sin\varphi,0)$, the magnetic point groups $2'2'2$ at $\varphi=n\pi/2$ ($n\in\mathbb Z$) are nonpolar: the three orthogonal twofold operations $\{C_{2x},C_{2y},C_{2z}\}$ collectively forbid polarization. At generic in-plane orientations, both magnetic classes retain the polar magnetic point group $2'$, whose $C_{2z}\mathcal T$ operation forbids $P_x$ and $P_y$ while allowing $P_z$. Consistent with these constraints, the leading effective magnetoelectric coupling for the collinear configurations considered here takes the form $F_{\mathrm{ME}}=\lambda_{z}P_zL_xL_y$. Minimizing this coupling together with the dielectric energy yields $P_z\propto\sin2\varphi$~\cite{Murakawa2010_PRL,Yamauchi2011_PRB}. Our calculations confirm this leading angular dependence for both the monolayer and bilayer [Fig.~\ref{fig2}(e)]. The distinct symmetry constraints thus allow the layer number (odd vs even) to change the magnetic class while preserving the polarization selection rule.

\begin{figure}[tbp]
    \centering
    \includegraphics[width=1\columnwidth]{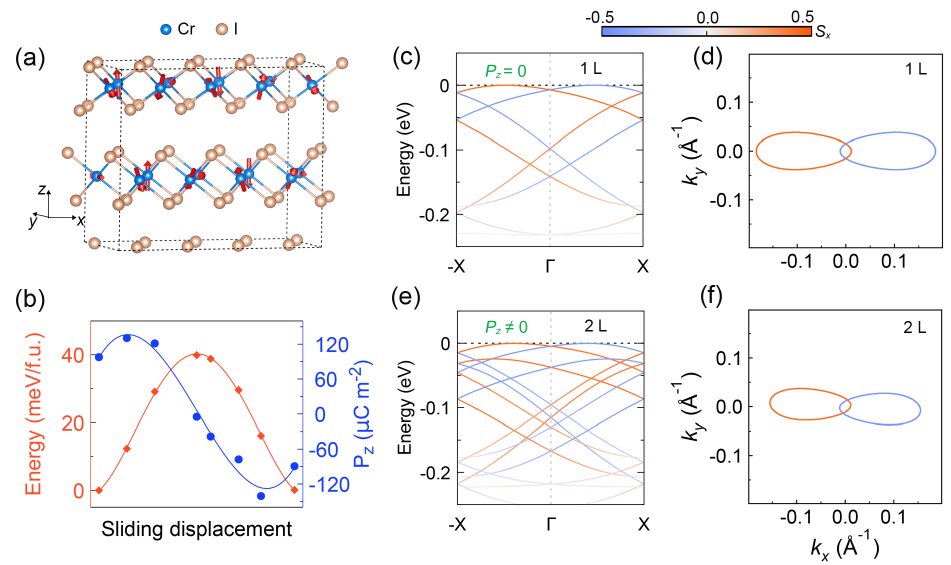}
    \caption{\label{fig3}Thickness-dependent selection of out-of-plane polarization within the $p$-wave magnetic class in CrI$_2$. (a) Crystal structure and commensurate proper-screw magnetic order. (b) Sliding energy profile and out-of-plane polarization $P_z$ along the bilayer polarization-reversal pathway. (c), (e) Nonrelativistic spin-resolved band structures of the monolayer and bilayer, respectively. (d), (f) Corresponding odd-parity $s_x$ spin textures on constant-energy contours at about $E-E_v=-0.01$~eV, where $E_v$ denotes the valence-band maximum. }
\end{figure}

\textit{Layer-number selection of polar symmetry within a fixed magnetic class.---}Bulk orthorhombic CrI$_2$ crystallizes in the polar space group $Cmc2_1$, with distorted CrI$_6$ octahedra forming ribbon chains along $a$~\cite{Schneeloch2024_PRB,SQ-Zhang2022_PRB,Acharya2025,HS-Yu2025}. Below $\sim 17$~K, a proper-screw magnetic order develops with moments in the $bc$ plane and an incommensurate propagation vector close to $(0.249,0,0)$. Here we adopt the commensurate approximant $\bm q=(1/4,0,0)$ [Fig.~\ref{fig3}(a)]. The intralayer spin-translation symmetries $[C_{2x}\Vert t_x]$ and $[\mathcal T\Vert t_x]$ enforce $s_x(\bm k)=-s_x(-\bm k)$, yielding an odd-in-$\bm k$ $s_x$ texture and a leading linear $p$-wave spin splitting (Supplemental Fig.~\textcolor{blue}{S3}(a)).

We next consider monolayer and bilayer CrI$_2$ obtained from the native bulk stacking. The magnetic half-translation $t_x$ (given in fractional coordinates of the $4\times1\times1$ magnetic cell) lies within a single layer, so both 1L and 2L retain $[C_{2x}\Vert t_x]$ and $[\mathcal T\Vert t_x]$ and therefore remain in the same nonrelativistic $p$-wave magnetic class [Figs.~\ref{fig3}(c)--\ref{fig3}(f)]. In contrast, the polarization constraints depend on how the finite stack reduces the spatial symmetry. In our relaxed structures, the monolayer has centrosymmetric layer symmetry $c2/m11$; for the prescribed commensurate helix, the surviving inversion-containing spin operation $[C_{2y}\Vert\mathcal It]$ forces $\bm P=0$ in the nonrelativistic limit. The native bilayer stacking instead realizes layer symmetry $cm11$ and removes this inversion-containing spin symmetry, opening an out-of-plane polar channel and allowing $P_z\neq 0$. We find two opposite polar variants connected by interlayer sliding along [0$\bar{1}$0], separated by a barrier of $\sim 40$~meV per formula unit [Fig.~\ref{fig3}(b)].

With SOC, the independent spin rotation accompanying $\mathcal I$ is no longer a symmetry, so the allowed polarization is set by the magnetic point group. For the monolayer helix we obtain magnetic point group $21'$ (twofold axis along $x$), which permits $P_x$ but forbids $P_y$ and $P_z$; the sign of this spin-driven $P_x$ is locked to the proper-screw chirality and reverses when the chirality is reversed~\cite{HS-Yu2025}. The bilayer has magnetic point group $1'$, which imposes no directional constraint on $\bm P$, allowing the stacking-enabled $P_z$ to coexist with additional SOC-driven components.

Thus, in CrI$_2$ the magnetic class is essentially fixed by robust intralayer spin-translation symmetries, whereas the accessible polarization channels are thickness dependent: 1L forbids $P_z$ while multilayers allow it. This realizes layer-number-controlled polar selection within an unchanged magnetic class, without a recurring odd--even alternation (Tab.~\ref{tab:lp-one-six-bulk}).

\begin{figure*}[tp]
    \centering
    \includegraphics[width=1.9\columnwidth]{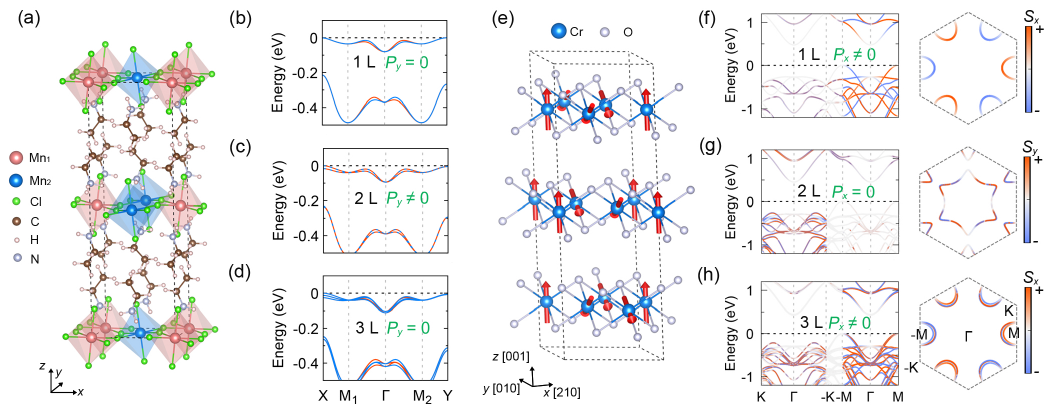}
    \caption{\label{fig4}Layer-parity selection of magnetic and polar states. (a) Bulk crystal structure and collinear antiferromagnetic order of (C$_2$H$_5$NH$_3$)$_2$[MnCl$_4$]. (b)-(d) Nonrelativistic spin-resolved band structures of the monolayer, bilayer, and trilayer hybrid halide, respectively. (e) ABC stacking and antichiral $120^\circ$ magnetic order in the LiCrO$_2$-derived CrO$_2$ model. The orthogonal axes are chosen as $x\parallel[210]$, $y\parallel[010]$, and $z\parallel[001]$ in the input hexagonal setting, with the ordered moments lying in the $yz$ plane. (f)-(h) Nonrelativistic spin-resolved band structures and constant-energy spin textures for 1L ($s_x$), 2L ($s_y$), and 3L ($s_x$), respectively. The $s_x$ textures are evaluated at $E-E_v=-0.1$~eV, while the $s_y$ texture is evaluated at $E-E_v=-0.27$~eV, where $E_v$ denotes the valence-band maximum. The polarization labels for the CrO$_2$ slabs refer to calculations with SOC.}
\end{figure*}

\textit{Concurrent layer-number selection of magnetic class and polar symmetry.---}The hybrid halide (C$_2$H$_5$NH$_3$)$_2$[MnCl$_4$] consists of corner-sharing MnCl$_6$ octahedral layers separated by ethylammonium ions [Fig.~\ref{fig4}(a)]. Its low-temperature bulk structure is centrosymmetric $Pbca$, and neutron diffraction reports antiferromagnetic order below $T_N\simeq42$~K~\cite{Achiwa1990,Groenendijk1979,Groenendijk1980}. In the nonrelativistic limit the spin group contains spin-exchanging glide operations such as $[C_2\Vert M_xt_{xy}]$ and $[C_2\Vert M_zt_{xz}]$, which allow a \(d\)-wave altermagnetic splitting (Supplemental Fig.~\textcolor{blue}{S3}(b)), while the spin-preserving inversion $[1\Vert\mathcal I]$ forbids a macroscopic polarization.

When cleaved into an $N$-layer slab, the same bulk stacking produces different finite-stack symmetries for odd and even $N$, so that both the magnetic class and the polar symmetry change simultaneously. For odd $N$, the slab retains the centrosymmetric layer group $p2_1/b11$. The glide $[C_2\Vert M_xt_{xy}]$ and the screw $[C_2\Vert C_{2x}t_{xy}]$ relate opposite-spin sublattices and permit \(d\)-wave altermagnetism [Figs.~\ref{fig4}(b) and \ref{fig4}(d)]. Structurally, alternating MnCl$_6$ rotations generate local layer dipoles, but inversion pairs these dipoles into an antipolar (antiferroelectric) arrangement, yielding zero net $\bm P$.

For even $N$, the slab symmetry becomes polar $pb2_1a$ and the retained spin group changes qualitatively. In addition to $[C_2\Vert M_xt_{xy}]$, the glide $[C_2\Vert M_zt_x]$ enforces full-zone spin degeneracy in 2D and selects type-IV collinear magnetism [Fig.~\ref{fig4}(c)]. This protection is not the conventional $\mathcal{IT}$ degeneracy of centrosymmetric antiferromagnets and is lifted once SOC is included, allowing spin-split bands. Meanwhile, the spatial mirrors $M_x$ and $M_z$ forbid $P_x$ and $P_z$ but allow an in-plane $P_y$, consistent with the calculated polarization of $\sim 2.7\times10^3~\mu\mathrm{C/m^2}$ along $y$. A plausible polarization-reversal pathway involves reorientation of the ethylammonium ions coupled to octahedral tilts/rotations; analogous mechanisms in related hybrid halides suggest that an in-plane electric field, possibly with thermal assistance, could drive such a rearrangement~\cite{ZY-Zhu2025b,J-Han2015,K-Ding2023_NC,Y-Lin2025_NC,W-Zhao2026b}. Therefore, the layer number (odd vs even) produces a coupled selection: odd-$N$ slabs realize an antipolar \(d\)-wave altermagnet, whereas even-$N$ slabs realize a polar type-IV magnet.

Beyond collinear magnetic-class selection, the layer number can also control noncollinear spin textures and SOC-induced polarization via the stacking of opposite vector spin chiralities. Bulk LiCrO$_2$ adopts the centrosymmetric ordered-rock-salt structure $R\bar{3}m$ with ABC-stacked triangular Cr layers. It exhibits dielectric anomalies at magnetic ordering without a detectable macroscopic polarization. The proper-screw $120^\circ$ order with alternating interlayer vector chirality has therefore been discussed in connection with an antiferroelectric scenario~\cite{Seki2008,Toth2016,Alexander2007}. To isolate the role of finite-stack symmetry, we construct idealized CrO$_2$ slabs by removing Li from the parent Cr--O framework while retaining the ABC registry and imposing an antichiral $120^\circ$ order [Fig.~\ref{fig4}(e)].

Without SOC, all considered coplanar stacks preserve the spin-only symmetry $[C_{2x}\mathcal T\Vert1]$, which imposes $E(\bm k;s_x,s_y,s_z)=E(-\bm k;-s_x,s_y,s_z)$. The layer number (odd vs even) then selects which spin components are symmetry allowed. Odd-$N$ slabs retain $[C_{2z}\Vert\mathcal It]$, whereas even-$N$ slabs retain $[1\Vert\mathcal It]$. Together with $[C_{2x}\mathcal T\Vert1]$, these give $[C_{2y}\mathcal T\Vert\mathcal It]$ for odd $N$ and $[C_{2x}\mathcal T\Vert\mathcal It]$ for even $N$. Consequently, for generic nondegenerate bands odd-$N$ slabs allow an odd-in-$\bm k$ $s_x$ component with $s_x(\bm k)=-s_x(-\bm k)$ while enforcing $s_y=0$, whereas even-$N$ slabs enforce $s_x=0$ and allow an even-in-$\bm k$ $s_y$ component with $s_y(\bm k)=s_y(-\bm k)$. Figures~\ref{fig4}(f)--\ref{fig4}(h) illustrate the resulting $s_x$ textures in 1L and 3L and the $s_y$ texture in 2L. The lowest-order symmetry-allowed channels are \(f\)-wave in 1L and \(d\)-wave in 2L, while slabs with three or more layers admit an \(s\)-wave channel (Tab.~\ref{tab:lp-one-six-bulk}).

The thickness-dependent polar response follows from the SOC-mediated coupling between vector spin chirality and polarization. Opposite chiralities contribute oppositely directed local polarizations in symmetry-related layers~\cite{HJ-Xiang2011,JJ-Zhang2018,C-Liu2024_PRL}. With alternating chirality along $z$, these contributions cancel for even $N$ but remain uncompensated for odd $N$. Consistently, SOC calculations yield net in-plane dipole moments $p_x=1.07\times10^{-3}$, $0$, and $1.06\times10^{-3}\,e\text{\AA}$ for 1L, 2L, and 3L (for the same in-plane cell), respectively. This behavior is also captured by the magnetic-symmetry analysis: without SOC, both $[C_{2z}\Vert\mathcal It]$ (odd $N$) and $[1\Vert\mathcal It]$ (even $N$) forbid a macroscopic polarization, whereas with SOC the inversion-related spin operation in odd-$N$ stacks is lost, allowing a chirality-driven $P_x$. For the ideal odd-$N$ configurations, the magnetic space group $C2'$ (point group $2'$ with axis along $x$) permits $P_x$ while forbidding $P_y$ and $P_z$. In contrast, even-$N$ slabs retain $P\bar{1}$, whose inversion forbids macroscopic polarization.

In conclusion, layer number selects unconventional magnetic and polar states through distinct symmetry constraints that act on electronic spin and electric polarization. When the operations protecting the magnetic class and those constraining $\bm P$ evolve differently with thickness, the layer number can change the magnetic class at fixed polar symmetry or change the allowed polarization within a fixed magnetic class. Conversely, when the relevant symmetry elements are altered in tandem (as in the hybrid halide) or when chirality stacking controls the compensation of local polar contributions (as in the CrO$_2$ model), thickness can drive concurrent evolution of magnetic and polar responses. This framework is broadly applicable to layered magnets with suitable stacking and magnetic symmetries, providing a route to engineer compensated spin textures and multiferroicity in finite stacks.

\begin{acknowledgments}
This work is supported by the National Key R\&D Program of China (Grant No. 2022YFA1402600), and the National Natural Science Foundation of China (Grants No. W2511003, No. 12674307, No. 12304066, and No. 12274321) .
\end{acknowledgments}


\begin{thebibliography}{79}%
\makeatletter
\providecommand \@ifxundefined [1]{%
 \@ifx{#1\undefined}
}%
\providecommand \@ifnum [1]{%
 \ifnum #1\expandafter \@firstoftwo
 \else \expandafter \@secondoftwo
 \fi
}%
\providecommand \@ifx [1]{%
 \ifx #1\expandafter \@firstoftwo
 \else \expandafter \@secondoftwo
 \fi
}%
\providecommand \natexlab [1]{#1}%
\providecommand \enquote  [1]{``#1''}%
\providecommand \bibnamefont  [1]{#1}%
\providecommand \bibfnamefont [1]{#1}%
\providecommand \citenamefont [1]{#1}%
\providecommand \href@noop [0]{\@secondoftwo}%
\providecommand \href [0]{\begingroup \@sanitize@url \@href}%
\providecommand \@href[1]{\@@startlink{#1}\@@href}%
\providecommand \@@href[1]{\endgroup#1\@@endlink}%
\providecommand \@sanitize@url [0]{\catcode `\\12\catcode `\$12\catcode
  `\&12\catcode `\#12\catcode `\^12\catcode `\_12\catcode `\%12\relax}%
\providecommand \@@startlink[1]{}%
\providecommand \@@endlink[0]{}%
\providecommand \url  [0]{\begingroup\@sanitize@url \@url }%
\providecommand \@url [1]{\endgroup\@href {#1}{\urlprefix }}%
\providecommand \urlprefix  [0]{URL }%
\providecommand \Eprint [0]{\href }%
\providecommand \doibase [0]{http://dx.doi.org/}%
\providecommand \selectlanguage [0]{\@gobble}%
\providecommand \bibinfo  [0]{\@secondoftwo}%
\providecommand \bibfield  [0]{\@secondoftwo}%
\providecommand \translation [1]{[#1]}%
\providecommand \BibitemOpen [0]{}%
\providecommand \bibitemStop [0]{}%
\providecommand \bibitemNoStop [0]{.\EOS\space}%
\providecommand \EOS [0]{\spacefactor3000\relax}%
\providecommand \BibitemShut  [1]{\csname bibitem#1\endcsname}%
\let\auto@bib@innerbib\@empty
\bibitem [{\citenamefont {Baltz}\ \emph {et~al.}(2018)\citenamefont {Baltz},
  \citenamefont {Manchon}, \citenamefont {Tsoi}, \citenamefont {Moriyama},
  \citenamefont {Ono},\ and\ \citenamefont {Tserkovnyak}}]{Baltz2018}%
  \BibitemOpen
  \bibfield  {author} {\bibinfo {author} {\bibfnamefont {V.}~\bibnamefont
  {Baltz}}, \bibinfo {author} {\bibfnamefont {A.}~\bibnamefont {Manchon}},
  \bibinfo {author} {\bibfnamefont {M.}~\bibnamefont {Tsoi}}, \bibinfo {author}
  {\bibfnamefont {T.}~\bibnamefont {Moriyama}}, \bibinfo {author}
  {\bibfnamefont {T.}~\bibnamefont {Ono}}, \ and\ \bibinfo {author}
  {\bibfnamefont {Y.}~\bibnamefont {Tserkovnyak}},\ }\href {\doibase
  10.1103/RevModPhys.90.015005} {\bibfield  {journal} {\bibinfo  {journal}
  {Rev. Mod. Phys.}\ }\textbf {\bibinfo {volume} {90}},\ \bibinfo {eid}
  {015005} (\bibinfo {year} {2018})}\BibitemShut {NoStop}%
\bibitem [{\citenamefont {Bai}\ \emph {et~al.}(2024)\citenamefont {Bai},
  \citenamefont {Feng}, \citenamefont {Liu}, \citenamefont {{\v{S}}mejkal},
  \citenamefont {Mokrousov},\ and\ \citenamefont {Yao}}]{L-Bai2024}%
  \BibitemOpen
  \bibfield  {author} {\bibinfo {author} {\bibfnamefont {L.}~\bibnamefont
  {Bai}}, \bibinfo {author} {\bibfnamefont {W.}~\bibnamefont {Feng}}, \bibinfo
  {author} {\bibfnamefont {S.}~\bibnamefont {Liu}}, \bibinfo {author}
  {\bibfnamefont {L.}~\bibnamefont {{\v{S}}mejkal}}, \bibinfo {author}
  {\bibfnamefont {Y.}~\bibnamefont {Mokrousov}}, \ and\ \bibinfo {author}
  {\bibfnamefont {Y.}~\bibnamefont {Yao}},\ }\href {\doibase
  10.1002/adfm.202409327} {\bibfield  {journal} {\bibinfo  {journal} {Adv.
  Funct. Mater.}\ }\textbf {\bibinfo {volume} {34}},\ \bibinfo {pages}
  {2409327} (\bibinfo {year} {2024})}\BibitemShut {NoStop}%
\bibitem [{\citenamefont {Guo}\ \emph {et~al.}(2025)\citenamefont {Guo},
  \citenamefont {Wang}, \citenamefont {Wang}, \citenamefont {Zhang},
  \citenamefont {Zhou},\ and\ \citenamefont {Cheng}}]{ZZ-Guo2025}%
  \BibitemOpen
  \bibfield  {author} {\bibinfo {author} {\bibfnamefont {Z.}~\bibnamefont
  {Guo}}, \bibinfo {author} {\bibfnamefont {X.}~\bibnamefont {Wang}}, \bibinfo
  {author} {\bibfnamefont {W.}~\bibnamefont {Wang}}, \bibinfo {author}
  {\bibfnamefont {G.}~\bibnamefont {Zhang}}, \bibinfo {author} {\bibfnamefont
  {X.}~\bibnamefont {Zhou}}, \ and\ \bibinfo {author} {\bibfnamefont
  {Z.}~\bibnamefont {Cheng}},\ }\href {\doibase 10.1002/adma.202505779}
  {\bibfield  {journal} {\bibinfo  {journal} {Adv. Mater.}\ }\textbf {\bibinfo
  {volume} {37}},\ \bibinfo {pages} {2505779} (\bibinfo {year}
  {2025})}\BibitemShut {NoStop}%
\bibitem [{\citenamefont {Chen}\ \emph {et~al.}(2025)\citenamefont {Chen},
  \citenamefont {Liu}, \citenamefont {Liu}, \citenamefont {Yu}, \citenamefont
  {Ren}, \citenamefont {Li}, \citenamefont {Zhang},\ and\ \citenamefont
  {Liu}}]{XB-Chen2025}%
  \BibitemOpen
  \bibfield  {author} {\bibinfo {author} {\bibfnamefont {X.}~\bibnamefont
  {Chen}}, \bibinfo {author} {\bibfnamefont {Y.}~\bibnamefont {Liu}}, \bibinfo
  {author} {\bibfnamefont {P.}~\bibnamefont {Liu}}, \bibinfo {author}
  {\bibfnamefont {Y.}~\bibnamefont {Yu}}, \bibinfo {author} {\bibfnamefont
  {J.}~\bibnamefont {Ren}}, \bibinfo {author} {\bibfnamefont {J.}~\bibnamefont
  {Li}}, \bibinfo {author} {\bibfnamefont {A.}~\bibnamefont {Zhang}}, \ and\
  \bibinfo {author} {\bibfnamefont {Q.}~\bibnamefont {Liu}},\ }\href {\doibase
  10.1038/s41586-025-08715-7} {\bibfield  {journal} {\bibinfo  {journal}
  {Nature}\ }\textbf {\bibinfo {volume} {640}},\ \bibinfo {pages} {349}
  (\bibinfo {year} {2025})}\BibitemShut {NoStop}%
\bibitem [{\citenamefont {Jungwirth}\ \emph {et~al.}(2026)\citenamefont
  {Jungwirth}, \citenamefont {Sinova}, \citenamefont {Fernandes}, \citenamefont
  {Liu}, \citenamefont {Watanabe}, \citenamefont {Murakami}, \citenamefont
  {Nakatsuji},\ and\ \citenamefont {{\v{S}}mejkal}}]{Jungwirth2026}%
  \BibitemOpen
  \bibfield  {author} {\bibinfo {author} {\bibfnamefont {T.}~\bibnamefont
  {Jungwirth}}, \bibinfo {author} {\bibfnamefont {J.}~\bibnamefont {Sinova}},
  \bibinfo {author} {\bibfnamefont {R.~M.}\ \bibnamefont {Fernandes}}, \bibinfo
  {author} {\bibfnamefont {Q.}~\bibnamefont {Liu}}, \bibinfo {author}
  {\bibfnamefont {H.}~\bibnamefont {Watanabe}}, \bibinfo {author}
  {\bibfnamefont {S.}~\bibnamefont {Murakami}}, \bibinfo {author}
  {\bibfnamefont {S.}~\bibnamefont {Nakatsuji}}, \ and\ \bibinfo {author}
  {\bibfnamefont {L.}~\bibnamefont {{\v{S}}mejkal}},\ }\href {\doibase
  10.1038/s41586-025-09883-2} {\bibfield  {journal} {\bibinfo  {journal}
  {Nature}\ }\textbf {\bibinfo {volume} {649}},\ \bibinfo {pages} {837}
  (\bibinfo {year} {2026})}\BibitemShut {NoStop}%
\bibitem [{\citenamefont {Bai}\ \emph {et~al.}(2025)\citenamefont {Bai},
  \citenamefont {Zhang}, \citenamefont {Feng},\ and\ \citenamefont
  {Yao}}]{L-Bai2025}%
  \BibitemOpen
  \bibfield  {author} {\bibinfo {author} {\bibfnamefont {L.}~\bibnamefont
  {Bai}}, \bibinfo {author} {\bibfnamefont {R.-W.}\ \bibnamefont {Zhang}},
  \bibinfo {author} {\bibfnamefont {W.}~\bibnamefont {Feng}}, \ and\ \bibinfo
  {author} {\bibfnamefont {Y.}~\bibnamefont {Yao}},\ }\href {\doibase
  10.1103/rn1l-d6cq} {\bibfield  {journal} {\bibinfo  {journal} {Phys. Rev.
  Lett.}\ }\textbf {\bibinfo {volume} {135}},\ \bibinfo {pages} {036702}
  (\bibinfo {year} {2025})}\BibitemShut {NoStop}%
\bibitem [{\citenamefont {Feng}\ \emph {et~al.}(2024)\citenamefont {Feng},
  \citenamefont {Zhou}, \citenamefont {Xu}, \citenamefont {Shi},\ and\
  \citenamefont {Li}}]{JQ-Feng2024}%
  \BibitemOpen
  \bibfield  {author} {\bibinfo {author} {\bibfnamefont {J.}~\bibnamefont
  {Feng}}, \bibinfo {author} {\bibfnamefont {X.}~\bibnamefont {Zhou}}, \bibinfo
  {author} {\bibfnamefont {M.}~\bibnamefont {Xu}}, \bibinfo {author}
  {\bibfnamefont {J.}~\bibnamefont {Shi}}, \ and\ \bibinfo {author}
  {\bibfnamefont {Y.}~\bibnamefont {Li}},\ }\href {\doibase
  10.1021/acs.nanolett.3c05052} {\bibfield  {journal} {\bibinfo  {journal}
  {Nano Lett.}\ }\textbf {\bibinfo {volume} {24}},\ \bibinfo {pages} {3898}
  (\bibinfo {year} {2024})}\BibitemShut {NoStop}%
\bibitem [{\citenamefont {Liu}\ \emph {et~al.}(2025)\citenamefont {Liu},
  \citenamefont {Guo}, \citenamefont {Li},\ and\ \citenamefont
  {Liu}}]{CC-Liu2025}%
  \BibitemOpen
  \bibfield  {author} {\bibinfo {author} {\bibfnamefont {Y.}~\bibnamefont
  {Liu}}, \bibinfo {author} {\bibfnamefont {S.-D.}\ \bibnamefont {Guo}},
  \bibinfo {author} {\bibfnamefont {Y.}~\bibnamefont {Li}}, \ and\ \bibinfo
  {author} {\bibfnamefont {C.-C.}\ \bibnamefont {Liu}},\ }\href {\doibase
  10.1103/PhysRevLett.134.116703} {\bibfield  {journal} {\bibinfo  {journal}
  {Phys. Rev. Lett.}\ }\textbf {\bibinfo {volume} {134}},\ \bibinfo {pages}
  {116703} (\bibinfo {year} {2025})}\BibitemShut {NoStop}%
\bibitem [{\citenamefont {Feng}\ \emph {et~al.}(2025)\citenamefont {Feng},
  \citenamefont {Zhou}, \citenamefont {Chen}, \citenamefont {Xu}, \citenamefont
  {Yang},\ and\ \citenamefont {Li}}]{JQ-Feng2025}%
  \BibitemOpen
  \bibfield  {author} {\bibinfo {author} {\bibfnamefont {J.}~\bibnamefont
  {Feng}}, \bibinfo {author} {\bibfnamefont {X.}~\bibnamefont {Zhou}}, \bibinfo
  {author} {\bibfnamefont {J.}~\bibnamefont {Chen}}, \bibinfo {author}
  {\bibfnamefont {M.}~\bibnamefont {Xu}}, \bibinfo {author} {\bibfnamefont
  {X.}~\bibnamefont {Yang}}, \ and\ \bibinfo {author} {\bibfnamefont
  {Y.}~\bibnamefont {Li}},\ }\href {\doibase 10.1103/jyq4-d4gs} {\bibfield
  {journal} {\bibinfo  {journal} {Phys. Rev. B}\ }\textbf {\bibinfo {volume}
  {111}},\ \bibinfo {pages} {214446} (\bibinfo {year} {2025})}\BibitemShut
  {NoStop}%
\bibitem [{\citenamefont {Guo}\ \emph {et~al.}(2026{\natexlab{a}})\citenamefont
  {Guo}, \citenamefont {Qian}, \citenamefont {Zhou}, \citenamefont {Wang},
  \citenamefont {Cheng},\ and\ \citenamefont {Wang}}]{ZZ-Guo2026}%
  \BibitemOpen
  \bibfield  {author} {\bibinfo {author} {\bibfnamefont {Z.}~\bibnamefont
  {Guo}}, \bibinfo {author} {\bibfnamefont {S.}~\bibnamefont {Qian}}, \bibinfo
  {author} {\bibfnamefont {X.}~\bibnamefont {Zhou}}, \bibinfo {author}
  {\bibfnamefont {W.}~\bibnamefont {Wang}}, \bibinfo {author} {\bibfnamefont
  {Z.}~\bibnamefont {Cheng}}, \ and\ \bibinfo {author} {\bibfnamefont
  {X.}~\bibnamefont {Wang}},\ }\href {\doibase 10.1038/s41467-025-67240-3}
  {\bibfield  {journal} {\bibinfo  {journal} {Nat. Commun.}\ }\textbf {\bibinfo
  {volume} {17}},\ \bibinfo {pages} {549} (\bibinfo {year}
  {2026}{\natexlab{a}})}\BibitemShut {NoStop}%
\bibitem [{\citenamefont {Zhou}\ \emph {et~al.}(2021)\citenamefont {Zhou},
  \citenamefont {Feng}, \citenamefont {Yang}, \citenamefont {Guo},\ and\
  \citenamefont {Yao}}]{XD-Zhou2021}%
  \BibitemOpen
  \bibfield  {author} {\bibinfo {author} {\bibfnamefont {X.}~\bibnamefont
  {Zhou}}, \bibinfo {author} {\bibfnamefont {W.}~\bibnamefont {Feng}}, \bibinfo
  {author} {\bibfnamefont {X.}~\bibnamefont {Yang}}, \bibinfo {author}
  {\bibfnamefont {G.-Y.}\ \bibnamefont {Guo}}, \ and\ \bibinfo {author}
  {\bibfnamefont {Y.}~\bibnamefont {Yao}},\ }\href {\doibase
  10.1103/PhysRevB.104.024401} {\bibfield  {journal} {\bibinfo  {journal}
  {Phys. Rev. B.}\ }\textbf {\bibinfo {volume} {104}},\ \bibinfo {pages}
  {024401} (\bibinfo {year} {2021})}\BibitemShut {NoStop}%
\bibitem [{\citenamefont {\ifmmode~\check{S}\else \v{S}\fi{}mejkal}\ \emph
  {et~al.}(2022{\natexlab{a}})\citenamefont {\ifmmode~\check{S}\else
  \v{S}\fi{}mejkal}, \citenamefont {Sinova},\ and\ \citenamefont
  {Jungwirth}}]{Smejkal2022a}%
  \BibitemOpen
  \bibfield  {author} {\bibinfo {author} {\bibfnamefont {L.}~\bibnamefont
  {\ifmmode~\check{S}\else \v{S}\fi{}mejkal}}, \bibinfo {author} {\bibfnamefont
  {J.}~\bibnamefont {Sinova}}, \ and\ \bibinfo {author} {\bibfnamefont
  {T.}~\bibnamefont {Jungwirth}},\ }\href {\doibase 10.1103/PhysRevX.12.040501}
  {\bibfield  {journal} {\bibinfo  {journal} {Phys. Rev. X}\ }\textbf {\bibinfo
  {volume} {12}},\ \bibinfo {pages} {040501} (\bibinfo {year}
  {2022}{\natexlab{a}})}\BibitemShut {NoStop}%
\bibitem [{\citenamefont {\ifmmode~\check{S}\else \v{S}\fi{}mejkal}\ \emph
  {et~al.}(2022{\natexlab{b}})\citenamefont {\ifmmode~\check{S}\else
  \v{S}\fi{}mejkal}, \citenamefont {Sinova},\ and\ \citenamefont
  {Jungwirth}}]{Smejkal2022b}%
  \BibitemOpen
  \bibfield  {author} {\bibinfo {author} {\bibfnamefont {L.}~\bibnamefont
  {\ifmmode~\check{S}\else \v{S}\fi{}mejkal}}, \bibinfo {author} {\bibfnamefont
  {J.}~\bibnamefont {Sinova}}, \ and\ \bibinfo {author} {\bibfnamefont
  {T.}~\bibnamefont {Jungwirth}},\ }\href {\doibase 10.1103/PhysRevX.12.031042}
  {\bibfield  {journal} {\bibinfo  {journal} {Phys. Rev. X}\ }\textbf {\bibinfo
  {volume} {12}},\ \bibinfo {pages} {031042} (\bibinfo {year}
  {2022}{\natexlab{b}})}\BibitemShut {NoStop}%
\bibitem [{\citenamefont {Zhou}\ \emph {et~al.}(2024)\citenamefont {Zhou},
  \citenamefont {Feng}, \citenamefont {Zhang}, \citenamefont
  {\ifmmode~\check{S}\else \v{S}\fi{}mejkal}, \citenamefont {Sinova},
  \citenamefont {Mokrousov},\ and\ \citenamefont {Yao}}]{XD-Zhou2024}%
  \BibitemOpen
  \bibfield  {author} {\bibinfo {author} {\bibfnamefont {X.}~\bibnamefont
  {Zhou}}, \bibinfo {author} {\bibfnamefont {W.}~\bibnamefont {Feng}}, \bibinfo
  {author} {\bibfnamefont {R.-W.}\ \bibnamefont {Zhang}}, \bibinfo {author}
  {\bibfnamefont {L.}~\bibnamefont {\ifmmode~\check{S}\else \v{S}\fi{}mejkal}},
  \bibinfo {author} {\bibfnamefont {J.}~\bibnamefont {Sinova}}, \bibinfo
  {author} {\bibfnamefont {Y.}~\bibnamefont {Mokrousov}}, \ and\ \bibinfo
  {author} {\bibfnamefont {Y.}~\bibnamefont {Yao}},\ }\href {\doibase
  10.1103/PhysRevLett.132.056701} {\bibfield  {journal} {\bibinfo  {journal}
  {Phys. Rev. Lett.}\ }\textbf {\bibinfo {volume} {132}},\ \bibinfo {pages}
  {056701} (\bibinfo {year} {2024})}\BibitemShut {NoStop}%
\bibitem [{\citenamefont {Ma}\ \emph {et~al.}(2021)\citenamefont {Ma},
  \citenamefont {Hu}, \citenamefont {Li}, \citenamefont {Liu}, \citenamefont
  {Yao}, \citenamefont {Jia},\ and\ \citenamefont {Liu}}]{HY-Ma2021}%
  \BibitemOpen
  \bibfield  {author} {\bibinfo {author} {\bibfnamefont {H.-Y.}\ \bibnamefont
  {Ma}}, \bibinfo {author} {\bibfnamefont {M.}~\bibnamefont {Hu}}, \bibinfo
  {author} {\bibfnamefont {N.}~\bibnamefont {Li}}, \bibinfo {author}
  {\bibfnamefont {J.}~\bibnamefont {Liu}}, \bibinfo {author} {\bibfnamefont
  {W.}~\bibnamefont {Yao}}, \bibinfo {author} {\bibfnamefont {J.-F.}\
  \bibnamefont {Jia}}, \ and\ \bibinfo {author} {\bibfnamefont
  {J.}~\bibnamefont {Liu}},\ }\href {\doibase 10.1038/s41467-021-23127-7}
  {\bibfield  {journal} {\bibinfo  {journal} {Nat. Commun.}\ }\textbf {\bibinfo
  {volume} {12}},\ \bibinfo {pages} {2846} (\bibinfo {year}
  {2021})}\BibitemShut {NoStop}%
\bibitem [{\citenamefont {Zhang}\ \emph {et~al.}(2024)\citenamefont {Zhang},
  \citenamefont {Cui}, \citenamefont {Li}, \citenamefont {Duan}, \citenamefont
  {Li}, \citenamefont {Yu},\ and\ \citenamefont {Yao}}]{RW-Zhang2024}%
  \BibitemOpen
  \bibfield  {author} {\bibinfo {author} {\bibfnamefont {R.-W.}\ \bibnamefont
  {Zhang}}, \bibinfo {author} {\bibfnamefont {C.}~\bibnamefont {Cui}}, \bibinfo
  {author} {\bibfnamefont {R.}~\bibnamefont {Li}}, \bibinfo {author}
  {\bibfnamefont {J.}~\bibnamefont {Duan}}, \bibinfo {author} {\bibfnamefont
  {L.}~\bibnamefont {Li}}, \bibinfo {author} {\bibfnamefont {Z.-M.}\
  \bibnamefont {Yu}}, \ and\ \bibinfo {author} {\bibfnamefont {Y.}~\bibnamefont
  {Yao}},\ }\href {\doibase 10.1103/PhysRevLett.133.056401} {\bibfield
  {journal} {\bibinfo  {journal} {Phys. Rev. Lett.}\ }\textbf {\bibinfo
  {volume} {133}},\ \bibinfo {pages} {056401} (\bibinfo {year}
  {2024})}\BibitemShut {NoStop}%
\bibitem [{\citenamefont {Tian}\ \emph {et~al.}(2026)\citenamefont {Tian},
  \citenamefont {Cui}, \citenamefont {Zhang}, \citenamefont {Duan},
  \citenamefont {Feng},\ and\ \citenamefont {Zhang}}]{M-Tian2026}%
  \BibitemOpen
  \bibfield  {author} {\bibinfo {author} {\bibfnamefont {M.}~\bibnamefont
  {Tian}}, \bibinfo {author} {\bibfnamefont {C.}~\bibnamefont {Cui}}, \bibinfo
  {author} {\bibfnamefont {Z.}~\bibnamefont {Zhang}}, \bibinfo {author}
  {\bibfnamefont {J.}~\bibnamefont {Duan}}, \bibinfo {author} {\bibfnamefont
  {W.}~\bibnamefont {Feng}}, \ and\ \bibinfo {author} {\bibfnamefont {R.-W.}\
  \bibnamefont {Zhang}},\ }\href {\doibase 10.1103/jp95-17sz} {\bibfield
  {journal} {\bibinfo  {journal} {Phys. Rev. Lett.}\ }\textbf {\bibinfo
  {volume} {136}},\ \bibinfo {pages} {206701} (\bibinfo {year}
  {2026})}\BibitemShut {NoStop}%
\bibitem [{\citenamefont {Hellenes}\ \emph {et~al.}(2023)\citenamefont
  {Hellenes}, \citenamefont {Jungwirth}, \citenamefont {Jaeschke-Ubiergo},
  \citenamefont {Chakraborty}, \citenamefont {Sinova},\ and\ \citenamefont
  {{\v{S}}mejkal}}]{Hellenes2023}%
  \BibitemOpen
  \bibfield  {author} {\bibinfo {author} {\bibfnamefont {A.~B.}\ \bibnamefont
  {Hellenes}}, \bibinfo {author} {\bibfnamefont {T.}~\bibnamefont {Jungwirth}},
  \bibinfo {author} {\bibfnamefont {R.}~\bibnamefont {Jaeschke-Ubiergo}},
  \bibinfo {author} {\bibfnamefont {A.}~\bibnamefont {Chakraborty}}, \bibinfo
  {author} {\bibfnamefont {J.}~\bibnamefont {Sinova}}, \ and\ \bibinfo {author}
  {\bibfnamefont {L.}~\bibnamefont {{\v{S}}mejkal}},\ }\href {\doibase
  10.48550/arXiv.2309.01607} {\bibfield  {journal} {\bibinfo  {journal}
  {arXiv:2309.01607}\ } (\bibinfo {year} {2023}),\
  10.48550/arXiv.2309.01607}\BibitemShut {NoStop}%
\bibitem [{\citenamefont {Huang}\ \emph {et~al.}(2026)\citenamefont {Huang},
  \citenamefont {Qin}, \citenamefont {Zhan}, \citenamefont {Xu}, \citenamefont
  {Ma},\ and\ \citenamefont {Wang}}]{SP-Huang2026}%
  \BibitemOpen
  \bibfield  {author} {\bibinfo {author} {\bibfnamefont {S.}~\bibnamefont
  {Huang}}, \bibinfo {author} {\bibfnamefont {Z.}~\bibnamefont {Qin}}, \bibinfo
  {author} {\bibfnamefont {F.}~\bibnamefont {Zhan}}, \bibinfo {author}
  {\bibfnamefont {D.-H.}\ \bibnamefont {Xu}}, \bibinfo {author} {\bibfnamefont
  {D.-S.}\ \bibnamefont {Ma}}, \ and\ \bibinfo {author} {\bibfnamefont
  {R.}~\bibnamefont {Wang}},\ }\href {\doibase 10.1103/9346-9jpf} {\bibfield
  {journal} {\bibinfo  {journal} {Phys. Rev. Lett.}\ }\textbf {\bibinfo
  {volume} {136}},\ \bibinfo {pages} {126703} (\bibinfo {year}
  {2026})}\BibitemShut {NoStop}%
\bibitem [{\citenamefont {Song}\ \emph {et~al.}(2025)\citenamefont {Song},
  \citenamefont {Stavri{\'c}}, \citenamefont {Barone}, \citenamefont
  {Droghetti}, \citenamefont {Antonenko}, \citenamefont {Venderbos},
  \citenamefont {Occhialini}, \citenamefont {Ilyas}, \citenamefont
  {Erge{\c{c}}en}, \citenamefont {Gedik} \emph {et~al.}}]{Q-Song2025}%
  \BibitemOpen
  \bibfield  {author} {\bibinfo {author} {\bibfnamefont {Q.}~\bibnamefont
  {Song}}, \bibinfo {author} {\bibfnamefont {S.}~\bibnamefont {Stavri{\'c}}},
  \bibinfo {author} {\bibfnamefont {P.}~\bibnamefont {Barone}}, \bibinfo
  {author} {\bibfnamefont {A.}~\bibnamefont {Droghetti}}, \bibinfo {author}
  {\bibfnamefont {D.~S.}\ \bibnamefont {Antonenko}}, \bibinfo {author}
  {\bibfnamefont {J.~W.}\ \bibnamefont {Venderbos}}, \bibinfo {author}
  {\bibfnamefont {C.~A.}\ \bibnamefont {Occhialini}}, \bibinfo {author}
  {\bibfnamefont {B.}~\bibnamefont {Ilyas}}, \bibinfo {author} {\bibfnamefont
  {E.}~\bibnamefont {Erge{\c{c}}en}}, \bibinfo {author} {\bibfnamefont
  {N.}~\bibnamefont {Gedik}},  \emph {et~al.},\ }\href {\doibase
  10.1038/s41586-025-09034-7} {\bibfield  {journal} {\bibinfo  {journal}
  {Nature}\ }\textbf {\bibinfo {volume} {642}},\ \bibinfo {pages} {64}
  (\bibinfo {year} {2025})}\BibitemShut {NoStop}%
\bibitem [{\citenamefont {Weng}\ \emph {et~al.}(2016)\citenamefont {Weng},
  \citenamefont {Lin}, \citenamefont {Dagotto},\ and\ \citenamefont
  {Dong}}]{YK-Weng2016}%
  \BibitemOpen
  \bibfield  {author} {\bibinfo {author} {\bibfnamefont {Y.}~\bibnamefont
  {Weng}}, \bibinfo {author} {\bibfnamefont {L.}~\bibnamefont {Lin}}, \bibinfo
  {author} {\bibfnamefont {E.}~\bibnamefont {Dagotto}}, \ and\ \bibinfo
  {author} {\bibfnamefont {S.}~\bibnamefont {Dong}},\ }\href {\doibase
  10.1103/PhysRevLett.117.037601} {\bibfield  {journal} {\bibinfo  {journal}
  {Phys. Rev. Lett.}\ }\textbf {\bibinfo {volume} {117}},\ \bibinfo {pages}
  {037601} (\bibinfo {year} {2016})}\BibitemShut {NoStop}%
\bibitem [{\citenamefont {Liu}\ \emph {et~al.}(2020)\citenamefont {Liu},
  \citenamefont {Pyatakov},\ and\ \citenamefont {Ren}}]{XG-Liu2020}%
  \BibitemOpen
  \bibfield  {author} {\bibinfo {author} {\bibfnamefont {X.}~\bibnamefont
  {Liu}}, \bibinfo {author} {\bibfnamefont {A.~P.}\ \bibnamefont {Pyatakov}}, \
  and\ \bibinfo {author} {\bibfnamefont {W.}~\bibnamefont {Ren}},\ }\href
  {\doibase 10.1103/PhysRevLett.125.247601} {\bibfield  {journal} {\bibinfo
  {journal} {Phys. Rev. Lett.}\ }\textbf {\bibinfo {volume} {125}},\ \bibinfo
  {eid} {247601} (\bibinfo {year} {2020})}\BibitemShut {NoStop}%
\bibitem [{\citenamefont {Sun}\ \emph {et~al.}(2025)\citenamefont {Sun},
  \citenamefont {Yang}, \citenamefont {Wang}, \citenamefont {Liu},
  \citenamefont {Wang}, \citenamefont {Huang},\ and\ \citenamefont
  {Cheng}}]{W-Sun2025}%
  \BibitemOpen
  \bibfield  {author} {\bibinfo {author} {\bibfnamefont {W.}~\bibnamefont
  {Sun}}, \bibinfo {author} {\bibfnamefont {C.}~\bibnamefont {Yang}}, \bibinfo
  {author} {\bibfnamefont {W.}~\bibnamefont {Wang}}, \bibinfo {author}
  {\bibfnamefont {Y.}~\bibnamefont {Liu}}, \bibinfo {author} {\bibfnamefont
  {X.}~\bibnamefont {Wang}}, \bibinfo {author} {\bibfnamefont {S.}~\bibnamefont
  {Huang}}, \ and\ \bibinfo {author} {\bibfnamefont {Z.}~\bibnamefont
  {Cheng}},\ }\href {\doibase 10.1002/adma.202502575} {\bibfield  {journal}
  {\bibinfo  {journal} {Adv. Mater.}\ }\textbf {\bibinfo {volume} {37}},\
  \bibinfo {pages} {2502575} (\bibinfo {year} {2025})}\BibitemShut {NoStop}%
\bibitem [{\citenamefont {Gu}\ \emph {et~al.}(2025)\citenamefont {Gu},
  \citenamefont {Liu}, \citenamefont {Zhu}, \citenamefont {Yananose},
  \citenamefont {Chen}, \citenamefont {Hu}, \citenamefont {Stroppa},\ and\
  \citenamefont {Liu}}]{MQ-Gu2025}%
  \BibitemOpen
  \bibfield  {author} {\bibinfo {author} {\bibfnamefont {M.}~\bibnamefont
  {Gu}}, \bibinfo {author} {\bibfnamefont {Y.}~\bibnamefont {Liu}}, \bibinfo
  {author} {\bibfnamefont {H.}~\bibnamefont {Zhu}}, \bibinfo {author}
  {\bibfnamefont {K.}~\bibnamefont {Yananose}}, \bibinfo {author}
  {\bibfnamefont {X.}~\bibnamefont {Chen}}, \bibinfo {author} {\bibfnamefont
  {Y.}~\bibnamefont {Hu}}, \bibinfo {author} {\bibfnamefont {A.}~\bibnamefont
  {Stroppa}}, \ and\ \bibinfo {author} {\bibfnamefont {Q.}~\bibnamefont
  {Liu}},\ }\href {\doibase 10.1103/PhysRevLett.134.106802} {\bibfield
  {journal} {\bibinfo  {journal} {Phys. Rev. Lett.}\ }\textbf {\bibinfo
  {volume} {134}},\ \bibinfo {pages} {106802} (\bibinfo {year}
  {2025})}\BibitemShut {NoStop}%
\bibitem [{\citenamefont {Zhu}\ \emph {et~al.}(2025{\natexlab{a}})\citenamefont
  {Zhu}, \citenamefont {Gu}, \citenamefont {Liu}, \citenamefont {Chen},
  \citenamefont {Li}, \citenamefont {Du},\ and\ \citenamefont
  {Liu}}]{YQ-Zhu2025}%
  \BibitemOpen
  \bibfield  {author} {\bibinfo {author} {\bibfnamefont {Y.}~\bibnamefont
  {Zhu}}, \bibinfo {author} {\bibfnamefont {M.}~\bibnamefont {Gu}}, \bibinfo
  {author} {\bibfnamefont {Y.}~\bibnamefont {Liu}}, \bibinfo {author}
  {\bibfnamefont {X.}~\bibnamefont {Chen}}, \bibinfo {author} {\bibfnamefont
  {Y.}~\bibnamefont {Li}}, \bibinfo {author} {\bibfnamefont {S.}~\bibnamefont
  {Du}}, \ and\ \bibinfo {author} {\bibfnamefont {Q.}~\bibnamefont {Liu}},\
  }\href {\doibase 10.1103/dmzg-ck2t} {\bibfield  {journal} {\bibinfo
  {journal} {Phys. Rev. Lett.}\ }\textbf {\bibinfo {volume} {135}},\ \bibinfo
  {pages} {056801} (\bibinfo {year} {2025}{\natexlab{a}})}\BibitemShut
  {NoStop}%
\bibitem [{\citenamefont {Duan}\ \emph {et~al.}(2025)\citenamefont {Duan},
  \citenamefont {Zhang}, \citenamefont {Zhu}, \citenamefont {Liu},
  \citenamefont {Zhang}, \citenamefont {\ifmmode \check{Z}\else
  \v{Z}\fi{}uti\ifmmode~\acute{c}\else \'{c}\fi{}},\ and\ \citenamefont
  {Zhou}}]{XK-Duan2025}%
  \BibitemOpen
  \bibfield  {author} {\bibinfo {author} {\bibfnamefont {X.}~\bibnamefont
  {Duan}}, \bibinfo {author} {\bibfnamefont {J.}~\bibnamefont {Zhang}},
  \bibinfo {author} {\bibfnamefont {Z.}~\bibnamefont {Zhu}}, \bibinfo {author}
  {\bibfnamefont {Y.}~\bibnamefont {Liu}}, \bibinfo {author} {\bibfnamefont
  {Z.}~\bibnamefont {Zhang}}, \bibinfo {author} {\bibfnamefont
  {I.}~\bibnamefont {\ifmmode \check{Z}\else
  \v{Z}\fi{}uti\ifmmode~\acute{c}\else \'{c}\fi{}}}, \ and\ \bibinfo {author}
  {\bibfnamefont {T.}~\bibnamefont {Zhou}},\ }\href {\doibase
  10.1103/PhysRevLett.134.106801} {\bibfield  {journal} {\bibinfo  {journal}
  {Phys. Rev. Lett.}\ }\textbf {\bibinfo {volume} {134}},\ \bibinfo {pages}
  {106801} (\bibinfo {year} {2025})}\BibitemShut {NoStop}%
\bibitem [{\citenamefont {Matsuda}\ \emph {et~al.}(2025)\citenamefont
  {Matsuda}, \citenamefont {Watanabe},\ and\ \citenamefont
  {Arita}}]{Matsuda2025}%
  \BibitemOpen
  \bibfield  {author} {\bibinfo {author} {\bibfnamefont {J.}~\bibnamefont
  {Matsuda}}, \bibinfo {author} {\bibfnamefont {H.}~\bibnamefont {Watanabe}}, \
  and\ \bibinfo {author} {\bibfnamefont {R.}~\bibnamefont {Arita}},\ }\href
  {\doibase 10.1103/vgcs-bn8g} {\bibfield  {journal} {\bibinfo  {journal}
  {Phys. Rev. Lett.}\ }\textbf {\bibinfo {volume} {134}},\ \bibinfo {pages}
  {226703} (\bibinfo {year} {2025})}\BibitemShut {NoStop}%
\bibitem [{\citenamefont {Zhao}\ \emph
  {et~al.}(2026{\natexlab{a}})\citenamefont {Zhao}, \citenamefont {Zhou},
  \citenamefont {Guo}, \citenamefont {Zhu}, \citenamefont {Chen}, \citenamefont
  {Li}, \citenamefont {Cheng}, \citenamefont {Wang},\ and\ \citenamefont
  {Wang}}]{W-Zhao2026a}%
  \BibitemOpen
  \bibfield  {author} {\bibinfo {author} {\bibfnamefont {W.}~\bibnamefont
  {Zhao}}, \bibinfo {author} {\bibfnamefont {X.}~\bibnamefont {Zhou}}, \bibinfo
  {author} {\bibfnamefont {Z.}~\bibnamefont {Guo}}, \bibinfo {author}
  {\bibfnamefont {T.}~\bibnamefont {Zhu}}, \bibinfo {author} {\bibfnamefont
  {J.}~\bibnamefont {Chen}}, \bibinfo {author} {\bibfnamefont {H.}~\bibnamefont
  {Li}}, \bibinfo {author} {\bibfnamefont {Z.}~\bibnamefont {Cheng}}, \bibinfo
  {author} {\bibfnamefont {X.}~\bibnamefont {Wang}}, \ and\ \bibinfo {author}
  {\bibfnamefont {W.}~\bibnamefont {Wang}},\ }\href {\doibase
  10.1038/s41467-026-72339-2} {\bibfield  {journal} {\bibinfo  {journal} {Nat.
  Commun.}\ }\textbf {\bibinfo {volume} {17}},\ \bibinfo {pages} {5663}
  (\bibinfo {year} {2026}{\natexlab{a}})}\BibitemShut {NoStop}%
\bibitem [{\citenamefont {Xiang}\ \emph {et~al.}(2011)\citenamefont {Xiang},
  \citenamefont {Kan}, \citenamefont {Zhang}, \citenamefont {Whangbo},\ and\
  \citenamefont {Gong}}]{HJ-Xiang2011}%
  \BibitemOpen
  \bibfield  {author} {\bibinfo {author} {\bibfnamefont {H.~J.}\ \bibnamefont
  {Xiang}}, \bibinfo {author} {\bibfnamefont {E.~J.}\ \bibnamefont {Kan}},
  \bibinfo {author} {\bibfnamefont {Y.}~\bibnamefont {Zhang}}, \bibinfo
  {author} {\bibfnamefont {M.-H.}\ \bibnamefont {Whangbo}}, \ and\ \bibinfo
  {author} {\bibfnamefont {X.~G.}\ \bibnamefont {Gong}},\ }\href {\doibase
  10.1103/PhysRevLett.107.157202} {\bibfield  {journal} {\bibinfo  {journal}
  {Phys. Rev. Lett.}\ }\textbf {\bibinfo {volume} {107}},\ \bibinfo {pages}
  {157202} (\bibinfo {year} {2011})}\BibitemShut {NoStop}%
\bibitem [{\citenamefont {Xiang}\ \emph {et~al.}(2013)\citenamefont {Xiang},
  \citenamefont {Wang}, \citenamefont {Whangbo},\ and\ \citenamefont
  {Gong}}]{HJ-Xiang2013}%
  \BibitemOpen
  \bibfield  {author} {\bibinfo {author} {\bibfnamefont {H.~J.}\ \bibnamefont
  {Xiang}}, \bibinfo {author} {\bibfnamefont {P.~S.}\ \bibnamefont {Wang}},
  \bibinfo {author} {\bibfnamefont {M.-H.}\ \bibnamefont {Whangbo}}, \ and\
  \bibinfo {author} {\bibfnamefont {X.~G.}\ \bibnamefont {Gong}},\ }\href
  {\doibase 10.1103/PhysRevB.88.054404} {\bibfield  {journal} {\bibinfo
  {journal} {Phys. Rev. B}\ }\textbf {\bibinfo {volume} {88}},\ \bibinfo
  {pages} {054404} (\bibinfo {year} {2013})}\BibitemShut {NoStop}%
\bibitem [{\citenamefont {Zhang}\ \emph {et~al.}(2018)\citenamefont {Zhang},
  \citenamefont {Lin}, \citenamefont {Zhang}, \citenamefont {Wu}, \citenamefont
  {Yakobson},\ and\ \citenamefont {Dong}}]{JJ-Zhang2018}%
  \BibitemOpen
  \bibfield  {author} {\bibinfo {author} {\bibfnamefont {J.-J.}\ \bibnamefont
  {Zhang}}, \bibinfo {author} {\bibfnamefont {L.}~\bibnamefont {Lin}}, \bibinfo
  {author} {\bibfnamefont {Y.}~\bibnamefont {Zhang}}, \bibinfo {author}
  {\bibfnamefont {M.}~\bibnamefont {Wu}}, \bibinfo {author} {\bibfnamefont
  {B.~I.}\ \bibnamefont {Yakobson}}, \ and\ \bibinfo {author} {\bibfnamefont
  {S.}~\bibnamefont {Dong}},\ }\href {\doibase 10.1021/jacs.8b06475} {\bibfield
   {journal} {\bibinfo  {journal} {J. Am. Chem. Soc.}\ }\textbf {\bibinfo
  {volume} {140}},\ \bibinfo {pages} {9768} (\bibinfo {year}
  {2018})}\BibitemShut {NoStop}%
\bibitem [{\citenamefont {Guo}\ \emph {et~al.}(2026{\natexlab{b}})\citenamefont
  {Guo}, \citenamefont {Xu}, \citenamefont {Yang}, \citenamefont {Zhang},\ and\
  \citenamefont {Wang}}]{WT-Guo2026}%
  \BibitemOpen
  \bibfield  {author} {\bibinfo {author} {\bibfnamefont {W.-T.}\ \bibnamefont
  {Guo}}, \bibinfo {author} {\bibfnamefont {J.}~\bibnamefont {Xu}}, \bibinfo
  {author} {\bibfnamefont {Y.}~\bibnamefont {Yang}}, \bibinfo {author}
  {\bibfnamefont {H.}~\bibnamefont {Zhang}}, \ and\ \bibinfo {author}
  {\bibfnamefont {H.}~\bibnamefont {Wang}},\ }\href {\doibase
  10.1038/s41467-026-73750-5} {\bibfield  {journal} {\bibinfo  {journal} {Nat.
  Commun.}\ }\textbf {\bibinfo {volume} {17}},\ \bibinfo {pages} {6889}
  (\bibinfo {year} {2026}{\natexlab{b}})}\BibitemShut {NoStop}%
\bibitem [{\citenamefont {Tu}\ \emph {et~al.}(2026)\citenamefont {Tu},
  \citenamefont {Wang}, \citenamefont {Zhou}, \citenamefont {Yan},
  \citenamefont {Liu}, \citenamefont {Xiang},\ and\ \citenamefont
  {Wan}}]{XH-Tu2026}%
  \BibitemOpen
  \bibfield  {author} {\bibinfo {author} {\bibfnamefont {X.}~\bibnamefont
  {Tu}}, \bibinfo {author} {\bibfnamefont {D.}~\bibnamefont {Wang}}, \bibinfo
  {author} {\bibfnamefont {H.}~\bibnamefont {Zhou}}, \bibinfo {author}
  {\bibfnamefont {S.}~\bibnamefont {Yan}}, \bibinfo {author} {\bibfnamefont
  {H.}~\bibnamefont {Liu}}, \bibinfo {author} {\bibfnamefont {H.}~\bibnamefont
  {Xiang}}, \ and\ \bibinfo {author} {\bibfnamefont {X.}~\bibnamefont {Wan}},\
  }\href {\doibase 10.1103/dzpt-kz32} {\bibfield  {journal} {\bibinfo
  {journal} {Phys. Rev. Lett.}\ }\textbf {\bibinfo {volume} {136}},\ \bibinfo
  {pages} {046802} (\bibinfo {year} {2026})}\BibitemShut {NoStop}%
\bibitem [{\citenamefont {Xie}\ \emph {et~al.}(2026)\citenamefont {Xie},
  \citenamefont {Meng}, \citenamefont {Guo}, \citenamefont {Zhou},
  \citenamefont {Qian}, \citenamefont {Yang}, \citenamefont {Wang},
  \citenamefont {Cheng},\ and\ \citenamefont {Wang}}]{CW-Xie2026}%
  \BibitemOpen
  \bibfield  {author} {\bibinfo {author} {\bibfnamefont {C.}~\bibnamefont
  {Xie}}, \bibinfo {author} {\bibfnamefont {W.}~\bibnamefont {Meng}}, \bibinfo
  {author} {\bibfnamefont {Z.}~\bibnamefont {Guo}}, \bibinfo {author}
  {\bibfnamefont {X.}~\bibnamefont {Zhou}}, \bibinfo {author} {\bibfnamefont
  {S.}~\bibnamefont {Qian}}, \bibinfo {author} {\bibfnamefont {T.}~\bibnamefont
  {Yang}}, \bibinfo {author} {\bibfnamefont {W.}~\bibnamefont {Wang}}, \bibinfo
  {author} {\bibfnamefont {Z.}~\bibnamefont {Cheng}}, \ and\ \bibinfo {author}
  {\bibfnamefont {X.}~\bibnamefont {Wang}},\ }\href {\doibase
  10.1002/adma.74303} {\bibfield  {journal} {\bibinfo  {journal} {Adv. Mater.}\
  }\textbf {\bibinfo {volume} {38}},\ \bibinfo {pages} {e74303} (\bibinfo
  {year} {2026})}\BibitemShut {NoStop}%
\bibitem [{\citenamefont {Xiao}\ \emph {et~al.}(2020)\citenamefont {Xiao},
  \citenamefont {Wang}, \citenamefont {Wang}, \citenamefont {Pemmaraju},
  \citenamefont {Wang}, \citenamefont {Muscher}, \citenamefont {Sie},
  \citenamefont {Nyby}, \citenamefont {Devereaux}, \citenamefont {Qian} \emph
  {et~al.}}]{J-Xiao2020}%
  \BibitemOpen
  \bibfield  {author} {\bibinfo {author} {\bibfnamefont {J.}~\bibnamefont
  {Xiao}}, \bibinfo {author} {\bibfnamefont {Y.}~\bibnamefont {Wang}}, \bibinfo
  {author} {\bibfnamefont {H.}~\bibnamefont {Wang}}, \bibinfo {author}
  {\bibfnamefont {C.}~\bibnamefont {Pemmaraju}}, \bibinfo {author}
  {\bibfnamefont {S.}~\bibnamefont {Wang}}, \bibinfo {author} {\bibfnamefont
  {P.}~\bibnamefont {Muscher}}, \bibinfo {author} {\bibfnamefont {E.~J.}\
  \bibnamefont {Sie}}, \bibinfo {author} {\bibfnamefont {C.~M.}\ \bibnamefont
  {Nyby}}, \bibinfo {author} {\bibfnamefont {T.~P.}\ \bibnamefont {Devereaux}},
  \bibinfo {author} {\bibfnamefont {X.}~\bibnamefont {Qian}},  \emph {et~al.},\
  }\href {\doibase 10.1038/s41567-020-0947-0} {\bibfield  {journal} {\bibinfo
  {journal} {Nat. Phys.}\ }\textbf {\bibinfo {volume} {16}},\ \bibinfo {pages}
  {1028} (\bibinfo {year} {2020})}\BibitemShut {NoStop}%
\bibitem [{\citenamefont {Yang}\ \emph {et~al.}(2021)\citenamefont {Yang},
  \citenamefont {Xu}, \citenamefont {Zhu}, \citenamefont {Niu}, \citenamefont
  {Xu}, \citenamefont {Peng}, \citenamefont {Cheng}, \citenamefont {Jia},
  \citenamefont {Huang}, \citenamefont {Xu}, \citenamefont {Lu},\ and\
  \citenamefont {Ye}}]{SQ-Yang2021}%
  \BibitemOpen
  \bibfield  {author} {\bibinfo {author} {\bibfnamefont {S.}~\bibnamefont
  {Yang}}, \bibinfo {author} {\bibfnamefont {X.}~\bibnamefont {Xu}}, \bibinfo
  {author} {\bibfnamefont {Y.}~\bibnamefont {Zhu}}, \bibinfo {author}
  {\bibfnamefont {R.}~\bibnamefont {Niu}}, \bibinfo {author} {\bibfnamefont
  {C.}~\bibnamefont {Xu}}, \bibinfo {author} {\bibfnamefont {Y.}~\bibnamefont
  {Peng}}, \bibinfo {author} {\bibfnamefont {X.}~\bibnamefont {Cheng}},
  \bibinfo {author} {\bibfnamefont {X.}~\bibnamefont {Jia}}, \bibinfo {author}
  {\bibfnamefont {Y.}~\bibnamefont {Huang}}, \bibinfo {author} {\bibfnamefont
  {X.}~\bibnamefont {Xu}}, \bibinfo {author} {\bibfnamefont {J.}~\bibnamefont
  {Lu}}, \ and\ \bibinfo {author} {\bibfnamefont {Y.}~\bibnamefont {Ye}},\
  }\href {\doibase 10.1103/PhysRevX.11.011003} {\bibfield  {journal} {\bibinfo
  {journal} {Phys. Rev. X}\ }\textbf {\bibinfo {volume} {11}},\ \bibinfo
  {pages} {011003} (\bibinfo {year} {2021})}\BibitemShut {NoStop}%
\bibitem [{\citenamefont {Meier}\ \emph {et~al.}(2026)\citenamefont {Meier},
  \citenamefont {Carta}, \citenamefont {Ederer},\ and\ \citenamefont
  {Cano}}]{Meier2026}%
  \BibitemOpen
  \bibfield  {author} {\bibinfo {author} {\bibfnamefont {Q.~N.}\ \bibnamefont
  {Meier}}, \bibinfo {author} {\bibfnamefont {A.}~\bibnamefont {Carta}},
  \bibinfo {author} {\bibfnamefont {C.}~\bibnamefont {Ederer}}, \ and\ \bibinfo
  {author} {\bibfnamefont {A.}~\bibnamefont {Cano}},\ }\href {\doibase
  10.1103/mm8t-82q4} {\bibfield  {journal} {\bibinfo  {journal} {Phys. Rev.
  Lett.}\ }\textbf {\bibinfo {volume} {136}},\ \bibinfo {pages} {116705}
  (\bibinfo {year} {2026})}\BibitemShut {NoStop}%
\bibitem [{\citenamefont {Pal}\ \emph {et~al.}(2022)\citenamefont {Pal},
  \citenamefont {Kuo}, \citenamefont {Hsu}, \citenamefont {Kakarla},
  \citenamefont {Tiwari}, \citenamefont {Chou}, \citenamefont {Patra},
  \citenamefont {Yanda}, \citenamefont {Blundo}, \citenamefont {Polimeni},
  \citenamefont {Sundaresan}, \citenamefont {Chuang},\ and\ \citenamefont
  {Yang}}]{Pal2022}%
  \BibitemOpen
  \bibfield  {author} {\bibinfo {author} {\bibfnamefont {A.}~\bibnamefont
  {Pal}}, \bibinfo {author} {\bibfnamefont {T.~W.}\ \bibnamefont {Kuo}},
  \bibinfo {author} {\bibfnamefont {C.-H.}\ \bibnamefont {Hsu}}, \bibinfo
  {author} {\bibfnamefont {D.~C.}\ \bibnamefont {Kakarla}}, \bibinfo {author}
  {\bibfnamefont {A.}~\bibnamefont {Tiwari}}, \bibinfo {author} {\bibfnamefont
  {M.~C.}\ \bibnamefont {Chou}}, \bibinfo {author} {\bibfnamefont
  {A.}~\bibnamefont {Patra}}, \bibinfo {author} {\bibfnamefont
  {P.}~\bibnamefont {Yanda}}, \bibinfo {author} {\bibfnamefont
  {E.}~\bibnamefont {Blundo}}, \bibinfo {author} {\bibfnamefont
  {A.}~\bibnamefont {Polimeni}}, \bibinfo {author} {\bibfnamefont
  {A.}~\bibnamefont {Sundaresan}}, \bibinfo {author} {\bibfnamefont {F.~C.}\
  \bibnamefont {Chuang}}, \ and\ \bibinfo {author} {\bibfnamefont {H.~D.}\
  \bibnamefont {Yang}},\ }\href {\doibase 10.1103/PhysRevB.105.024420}
  {\bibfield  {journal} {\bibinfo  {journal} {Phys. Rev. B}\ }\textbf {\bibinfo
  {volume} {105}},\ \bibinfo {pages} {024420} (\bibinfo {year}
  {2022})}\BibitemShut {NoStop}%
\bibitem [{\citenamefont {Zeng}\ and\ \citenamefont
  {Zhao}(2024)}]{SK-Zeng2024}%
  \BibitemOpen
  \bibfield  {author} {\bibinfo {author} {\bibfnamefont {S.}~\bibnamefont
  {Zeng}}\ and\ \bibinfo {author} {\bibfnamefont {Y.-J.}\ \bibnamefont
  {Zhao}},\ }\href {\doibase 10.1103/PhysRevB.110.054406} {\bibfield  {journal}
  {\bibinfo  {journal} {Phys. Rev. B}\ }\textbf {\bibinfo {volume} {110}},\
  \bibinfo {pages} {054406} (\bibinfo {year} {2024})}\BibitemShut {NoStop}%
\bibitem [{\citenamefont {Dhital}\ \emph {et~al.}(2025)\citenamefont {Dhital},
  \citenamefont {Kim}, \citenamefont {Wilson}, \citenamefont {Rai},
  \citenamefont {Stone}, \citenamefont {Pajerowski}, \citenamefont {Hao},
  \citenamefont {Gonzalez-Hernandez}, \citenamefont {Guerrero~Sanchez},
  \citenamefont {Choi}, \citenamefont {Bacsa},\ and\ \citenamefont
  {Mourigal}}]{Dhital2025}%
  \BibitemOpen
  \bibfield  {author} {\bibinfo {author} {\bibfnamefont {C.}~\bibnamefont
  {Dhital}}, \bibinfo {author} {\bibfnamefont {C.}~\bibnamefont {Kim}},
  \bibinfo {author} {\bibfnamefont {B.}~\bibnamefont {Wilson}}, \bibinfo
  {author} {\bibfnamefont {R.}~\bibnamefont {Rai}}, \bibinfo {author}
  {\bibfnamefont {M.}~\bibnamefont {Stone}}, \bibinfo {author} {\bibfnamefont
  {D.}~\bibnamefont {Pajerowski}}, \bibinfo {author} {\bibfnamefont
  {Y.}~\bibnamefont {Hao}}, \bibinfo {author} {\bibfnamefont {R.}~\bibnamefont
  {Gonzalez-Hernandez}}, \bibinfo {author} {\bibfnamefont {J.}~\bibnamefont
  {Guerrero~Sanchez}}, \bibinfo {author} {\bibfnamefont {E.~S.}\ \bibnamefont
  {Choi}}, \bibinfo {author} {\bibfnamefont {J.}~\bibnamefont {Bacsa}}, \ and\
  \bibinfo {author} {\bibfnamefont {M.~M.}\ \bibnamefont {Mourigal}},\ }\href
  {\doibase 10.1103/vqnq-rb68} {\bibfield  {journal} {\bibinfo  {journal}
  {Phys. Rev. Mater.}\ }\textbf {\bibinfo {volume} {9}},\ \bibinfo {pages}
  {104412} (\bibinfo {year} {2025})}\BibitemShut {NoStop}%
\bibitem [{\citenamefont {Li}\ \emph {et~al.}(2025)\citenamefont {Li},
  \citenamefont {Coles}, \citenamefont {Gui}, \citenamefont {Park},
  \citenamefont {Wu}, \citenamefont {Chen}, \citenamefont {Chen}, \citenamefont
  {Wang}, \citenamefont {Cao}, \citenamefont {Stadler}, \citenamefont
  {Chmaissem}, \citenamefont {Young}, \citenamefont {Rosenkranz},\ and\
  \citenamefont {DiTusa}}]{Y-Li2025PRB}%
  \BibitemOpen
  \bibfield  {author} {\bibinfo {author} {\bibfnamefont {Y.}~\bibnamefont
  {Li}}, \bibinfo {author} {\bibfnamefont {J.}~\bibnamefont {Coles}}, \bibinfo
  {author} {\bibfnamefont {X.}~\bibnamefont {Gui}}, \bibinfo {author}
  {\bibfnamefont {H.}~\bibnamefont {Park}}, \bibinfo {author} {\bibfnamefont
  {Y.}~\bibnamefont {Wu}}, \bibinfo {author} {\bibfnamefont {X.}~\bibnamefont
  {Chen}}, \bibinfo {author} {\bibfnamefont {J.-h.}\ \bibnamefont {Chen}},
  \bibinfo {author} {\bibfnamefont {X.}~\bibnamefont {Wang}}, \bibinfo {author}
  {\bibfnamefont {H.}~\bibnamefont {Cao}}, \bibinfo {author} {\bibfnamefont
  {S.}~\bibnamefont {Stadler}}, \bibinfo {author} {\bibfnamefont
  {O.}~\bibnamefont {Chmaissem}}, \bibinfo {author} {\bibfnamefont {D.~P.}\
  \bibnamefont {Young}}, \bibinfo {author} {\bibfnamefont {S.}~\bibnamefont
  {Rosenkranz}}, \ and\ \bibinfo {author} {\bibfnamefont {J.~F.}\ \bibnamefont
  {DiTusa}},\ }\href {\doibase 10.1103/PhysRevB.111.104434} {\bibfield
  {journal} {\bibinfo  {journal} {Phys. Rev. B}\ }\textbf {\bibinfo {volume}
  {111}},\ \bibinfo {pages} {104434} (\bibinfo {year} {2025})}\BibitemShut
  {NoStop}%
\bibitem [{\citenamefont {Zhang}\ \emph {et~al.}(2025)\citenamefont {Zhang},
  \citenamefont {Wang}, \citenamefont {Zhang}, \citenamefont {Liu},
  \citenamefont {Sun}, \citenamefont {Li}, \citenamefont {Nie}, \citenamefont
  {Zhang}, \citenamefont {Yu}, \citenamefont {Wang} \emph
  {et~al.}}]{ZY-Zhang2025}%
  \BibitemOpen
  \bibfield  {author} {\bibinfo {author} {\bibfnamefont {Z.-Y.}\ \bibnamefont
  {Zhang}}, \bibinfo {author} {\bibfnamefont {J.-W.}\ \bibnamefont {Wang}},
  \bibinfo {author} {\bibfnamefont {Y.}~\bibnamefont {Zhang}}, \bibinfo
  {author} {\bibfnamefont {J.}~\bibnamefont {Liu}}, \bibinfo {author}
  {\bibfnamefont {Y.}~\bibnamefont {Sun}}, \bibinfo {author} {\bibfnamefont
  {S.}~\bibnamefont {Li}}, \bibinfo {author} {\bibfnamefont {J.}~\bibnamefont
  {Nie}}, \bibinfo {author} {\bibfnamefont {J.}~\bibnamefont {Zhang}}, \bibinfo
  {author} {\bibfnamefont {Q.}~\bibnamefont {Yu}}, \bibinfo {author}
  {\bibfnamefont {X.}~\bibnamefont {Wang}},  \emph {et~al.},\ }\href {\doibase
  10.1016/j.matt.2025.102247} {\bibfield  {journal} {\bibinfo  {journal}
  {Matter}\ }\textbf {\bibinfo {volume} {8}},\ \bibinfo {pages} {102247}
  (\bibinfo {year} {2025})}\BibitemShut {NoStop}%
\bibitem [{\citenamefont {Wilson}\ \emph {et~al.}(2025)\citenamefont {Wilson},
  \citenamefont {Acharya}, \citenamefont {Choi}, \citenamefont {Rai},
  \citenamefont {Zhang}, \citenamefont {Calder}, \citenamefont
  {Gonzalez-Hernandez}, \citenamefont {Sanchez},\ and\ \citenamefont
  {Dhital}}]{Wilson2025}%
  \BibitemOpen
  \bibfield  {author} {\bibinfo {author} {\bibfnamefont {B.}~\bibnamefont
  {Wilson}}, \bibinfo {author} {\bibfnamefont {A.~R.}\ \bibnamefont {Acharya}},
  \bibinfo {author} {\bibfnamefont {E.~S.}\ \bibnamefont {Choi}}, \bibinfo
  {author} {\bibfnamefont {R.}~\bibnamefont {Rai}}, \bibinfo {author}
  {\bibfnamefont {Q.}~\bibnamefont {Zhang}}, \bibinfo {author} {\bibfnamefont
  {S.}~\bibnamefont {Calder}}, \bibinfo {author} {\bibfnamefont
  {R.}~\bibnamefont {Gonzalez-Hernandez}}, \bibinfo {author} {\bibfnamefont
  {J.~G.}\ \bibnamefont {Sanchez}}, \ and\ \bibinfo {author} {\bibfnamefont
  {C.}~\bibnamefont {Dhital}},\ }\href {\doibase 10.1016/j.jmmm.2025.172963}
  {\bibfield  {journal} {\bibinfo  {journal} {J. Mag. Mag. Mater.}\ }\textbf
  {\bibinfo {volume} {622}},\ \bibinfo {pages} {172963} (\bibinfo {year}
  {2025})}\BibitemShut {NoStop}%
\bibitem [{Sup()}]{SuppMater}%
  \BibitemOpen
  \href@noop {} {\bibinfo  {journal} {See Supplemental Material at
  http://link.aps.org/xxx, which includes a detailed description of
  computational methods, supplemental figures and table,and
  Refs.~\cite{Bloechl1994,Kresse1996a,Perdew1996,Gallego2016,Gallego2016b,Schneeloch2024_PRB,CCDC2026,Grimme2010,Grimme2011,Dudarev1998,Toth2016,Schneeloch2024_PRB,Liechtenstein1995,Y-Li2025PRB,ZY-Zhu2025b,Smith1993,Mostofi2008,YT-Yu2026_NSR,Stokes,Stokes2005,Depmeier1977,ZH-Lu2002,Wilson2025}}\
  }\BibitemShut {NoStop}%
\bibitem [{\citenamefont {Murakawa}\ \emph {et~al.}(2010)\citenamefont
  {Murakawa}, \citenamefont {Onose}, \citenamefont {Miyahara}, \citenamefont
  {Furukawa},\ and\ \citenamefont {Tokura}}]{Murakawa2010_PRL}%
  \BibitemOpen
\bibfield  {journal} {  }\bibfield  {author} {\bibinfo {author} {\bibfnamefont
  {H.}~\bibnamefont {Murakawa}}, \bibinfo {author} {\bibfnamefont
  {Y.}~\bibnamefont {Onose}}, \bibinfo {author} {\bibfnamefont
  {S.}~\bibnamefont {Miyahara}}, \bibinfo {author} {\bibfnamefont
  {N.}~\bibnamefont {Furukawa}}, \ and\ \bibinfo {author} {\bibfnamefont
  {Y.}~\bibnamefont {Tokura}},\ }\href {\doibase
  10.1103/PhysRevLett.105.137202} {\bibfield  {journal} {\bibinfo  {journal}
  {Phys. Rev. Lett.}\ }\textbf {\bibinfo {volume} {105}},\ \bibinfo {pages}
  {137202} (\bibinfo {year} {2010})}\BibitemShut {NoStop}%
\bibitem [{\citenamefont {Yamauchi}\ \emph {et~al.}(2011)\citenamefont
  {Yamauchi}, \citenamefont {Barone},\ and\ \citenamefont
  {Picozzi}}]{Yamauchi2011_PRB}%
  \BibitemOpen
  \bibfield  {author} {\bibinfo {author} {\bibfnamefont {K.}~\bibnamefont
  {Yamauchi}}, \bibinfo {author} {\bibfnamefont {P.}~\bibnamefont {Barone}}, \
  and\ \bibinfo {author} {\bibfnamefont {S.}~\bibnamefont {Picozzi}},\ }\href
  {\doibase 10.1103/PhysRevB.84.165137} {\bibfield  {journal} {\bibinfo
  {journal} {Phys. Rev. B}\ }\textbf {\bibinfo {volume} {84}},\ \bibinfo
  {pages} {165137} (\bibinfo {year} {2011})}\BibitemShut {NoStop}%
\bibitem [{\citenamefont {Schneeloch}\ \emph {et~al.}(2024)\citenamefont
  {Schneeloch}, \citenamefont {Liu}, \citenamefont {Balachandran},
  \citenamefont {Zhang},\ and\ \citenamefont {Louca}}]{Schneeloch2024_PRB}%
  \BibitemOpen
  \bibfield  {author} {\bibinfo {author} {\bibfnamefont {J.~A.}\ \bibnamefont
  {Schneeloch}}, \bibinfo {author} {\bibfnamefont {S.}~\bibnamefont {Liu}},
  \bibinfo {author} {\bibfnamefont {P.~V.}\ \bibnamefont {Balachandran}},
  \bibinfo {author} {\bibfnamefont {Q.}~\bibnamefont {Zhang}}, \ and\ \bibinfo
  {author} {\bibfnamefont {D.}~\bibnamefont {Louca}},\ }\href {\doibase
  10.1103/PhysRevB.109.144403} {\bibfield  {journal} {\bibinfo  {journal}
  {Phys. Rev. B}\ }\textbf {\bibinfo {volume} {109}},\ \bibinfo {pages}
  {144403} (\bibinfo {year} {2024})}\BibitemShut {NoStop}%
\bibitem [{\citenamefont {Zhang}\ \emph {et~al.}(2022)\citenamefont {Zhang},
  \citenamefont {Tang}, \citenamefont {Song},\ and\ \citenamefont
  {Zhang}}]{SQ-Zhang2022_PRB}%
  \BibitemOpen
  \bibfield  {author} {\bibinfo {author} {\bibfnamefont {S.}~\bibnamefont
  {Zhang}}, \bibinfo {author} {\bibfnamefont {F.}~\bibnamefont {Tang}},
  \bibinfo {author} {\bibfnamefont {X.}~\bibnamefont {Song}}, \ and\ \bibinfo
  {author} {\bibfnamefont {X.}~\bibnamefont {Zhang}},\ }\href {\doibase
  10.1103/PhysRevB.105.104105} {\bibfield  {journal} {\bibinfo  {journal}
  {Phys. Rev. B}\ }\textbf {\bibinfo {volume} {105}},\ \bibinfo {pages}
  {104105} (\bibinfo {year} {2022})}\BibitemShut {NoStop}%
\bibitem [{\citenamefont {Acharya}\ \emph {et~al.}(2025)\citenamefont
  {Acharya}, \citenamefont {Huang}, \citenamefont {Tsymbal},\ and\
  \citenamefont {Paudel}}]{Acharya2025}%
  \BibitemOpen
  \bibfield  {author} {\bibinfo {author} {\bibfnamefont {K.}~\bibnamefont
  {Acharya}}, \bibinfo {author} {\bibfnamefont {K.}~\bibnamefont {Huang}},
  \bibinfo {author} {\bibfnamefont {E.~Y.}\ \bibnamefont {Tsymbal}}, \ and\
  \bibinfo {author} {\bibfnamefont {T.~R.}\ \bibnamefont {Paudel}},\ }\href
  {\doibase 10.1103/PhysRevB.111.094435} {\bibfield  {journal} {\bibinfo
  {journal} {Phys. Rev. B}\ }\textbf {\bibinfo {volume} {111}},\ \bibinfo
  {pages} {094435} (\bibinfo {year} {2025})}\BibitemShut {NoStop}%
\bibitem [{\citenamefont {Yu}\ \emph {et~al.}(2026{\natexlab{a}})\citenamefont
  {Yu}, \citenamefont {Ni},\ and\ \citenamefont {Cao}}]{HS-Yu2025}%
  \BibitemOpen
  \bibfield  {author} {\bibinfo {author} {\bibfnamefont {H.-S.}\ \bibnamefont
  {Yu}}, \bibinfo {author} {\bibfnamefont {X.-S.}\ \bibnamefont {Ni}}, \ and\
  \bibinfo {author} {\bibfnamefont {K.}~\bibnamefont {Cao}},\ }\href {\doibase
  10.1038/s41524-025-01912-y} {\bibfield  {journal} {\bibinfo  {journal} {npj
  Comput. Mater.}\ }\textbf {\bibinfo {volume} {12}},\ \bibinfo {pages} {45}
  (\bibinfo {year} {2026}{\natexlab{a}})}\BibitemShut {NoStop}%
\bibitem [{\citenamefont {Achiwa}\ \emph {et~al.}(1990)\citenamefont {Achiwa},
  \citenamefont {Matsuyama},\ and\ \citenamefont {Yoshinari}}]{Achiwa1990}%
  \BibitemOpen
  \bibfield  {author} {\bibinfo {author} {\bibfnamefont {N.}~\bibnamefont
  {Achiwa}}, \bibinfo {author} {\bibfnamefont {T.}~\bibnamefont {Matsuyama}}, \
  and\ \bibinfo {author} {\bibfnamefont {T.}~\bibnamefont {Yoshinari}},\ }\href
  {\doibase 10.1080/01411599008207933} {\bibfield  {journal} {\bibinfo
  {journal} {Phase Transitions}\ }\textbf {\bibinfo {volume} {28}},\ \bibinfo
  {pages} {79} (\bibinfo {year} {1990})}\BibitemShut {NoStop}%
\bibitem [{\citenamefont {Groenendijk}\ \emph {et~al.}(1979)\citenamefont
  {Groenendijk}, \citenamefont {Van~Duyneveldt},\ and\ \citenamefont
  {Willett}}]{Groenendijk1979}%
  \BibitemOpen
  \bibfield  {author} {\bibinfo {author} {\bibfnamefont {H.}~\bibnamefont
  {Groenendijk}}, \bibinfo {author} {\bibfnamefont {A.}~\bibnamefont
  {Van~Duyneveldt}}, \ and\ \bibinfo {author} {\bibfnamefont {R.}~\bibnamefont
  {Willett}},\ }\href {\doibase 10.1016/0378-4363(79)90071-8} {\bibfield
  {journal} {\bibinfo  {journal} {Physica B+ C}\ }\textbf {\bibinfo {volume}
  {98}},\ \bibinfo {pages} {53} (\bibinfo {year} {1979})}\BibitemShut {NoStop}%
\bibitem [{\citenamefont {Groenendijk}\ \emph {et~al.}(1980)\citenamefont
  {Groenendijk}, \citenamefont {Van~Duyneveldt},\ and\ \citenamefont
  {Willett}}]{Groenendijk1980}%
  \BibitemOpen
  \bibfield  {author} {\bibinfo {author} {\bibfnamefont {H.}~\bibnamefont
  {Groenendijk}}, \bibinfo {author} {\bibfnamefont {A.}~\bibnamefont
  {Van~Duyneveldt}}, \ and\ \bibinfo {author} {\bibfnamefont {R.}~\bibnamefont
  {Willett}},\ }\href {\doibase 10.1016/0378-4363(80)90031-5} {\bibfield
  {journal} {\bibinfo  {journal} {Physica B+ C}\ }\textbf {\bibinfo {volume}
  {101}},\ \bibinfo {pages} {320} (\bibinfo {year} {1980})}\BibitemShut
  {NoStop}%
\bibitem [{\citenamefont {Zhu}\ \emph {et~al.}(2025{\natexlab{b}})\citenamefont
  {Zhu}, \citenamefont {Liu}, \citenamefont {Duan}, \citenamefont {Zhang},
  \citenamefont {Hao}, \citenamefont {Wei}, \citenamefont {{\v{Z}}uti{\'c}},\
  and\ \citenamefont {Zhou}}]{ZY-Zhu2025b}%
  \BibitemOpen
  \bibfield  {author} {\bibinfo {author} {\bibfnamefont {Z.}~\bibnamefont
  {Zhu}}, \bibinfo {author} {\bibfnamefont {Y.}~\bibnamefont {Liu}}, \bibinfo
  {author} {\bibfnamefont {X.}~\bibnamefont {Duan}}, \bibinfo {author}
  {\bibfnamefont {J.}~\bibnamefont {Zhang}}, \bibinfo {author} {\bibfnamefont
  {B.}~\bibnamefont {Hao}}, \bibinfo {author} {\bibfnamefont {S.-H.}\
  \bibnamefont {Wei}}, \bibinfo {author} {\bibfnamefont {I.}~\bibnamefont
  {{\v{Z}}uti{\'c}}}, \ and\ \bibinfo {author} {\bibfnamefont {T.}~\bibnamefont
  {Zhou}},\ }\href {\doibase 10.1007/s11433-025-2778-3} {\bibfield  {journal}
  {\bibinfo  {journal} {Sci. China Phys. Mech. Astron.}\ }\textbf {\bibinfo
  {volume} {68}},\ \bibinfo {pages} {127562} (\bibinfo {year}
  {2025}{\natexlab{b}})}\BibitemShut {NoStop}%
\bibitem [{\citenamefont {Han}\ \emph {et~al.}(2015)\citenamefont {Han},
  \citenamefont {Nishihara}, \citenamefont {Inoue},\ and\ \citenamefont
  {Kurmoo}}]{J-Han2015}%
  \BibitemOpen
  \bibfield  {author} {\bibinfo {author} {\bibfnamefont {J.}~\bibnamefont
  {Han}}, \bibinfo {author} {\bibfnamefont {S.}~\bibnamefont {Nishihara}},
  \bibinfo {author} {\bibfnamefont {K.}~\bibnamefont {Inoue}}, \ and\ \bibinfo
  {author} {\bibfnamefont {M.}~\bibnamefont {Kurmoo}},\ }\href {\doibase
  10.1021/ic5030229} {\bibfield  {journal} {\bibinfo  {journal} {Inorg. Chem.}\
  }\textbf {\bibinfo {volume} {54}},\ \bibinfo {pages} {2866} (\bibinfo {year}
  {2015})}\BibitemShut {NoStop}%
\bibitem [{\citenamefont {Ding}\ \emph {et~al.}(2023)\citenamefont {Ding},
  \citenamefont {Ye}, \citenamefont {Su}, \citenamefont {Xiong}, \citenamefont
  {Du}, \citenamefont {You}, \citenamefont {Zhang}, \citenamefont {Dong},
  \citenamefont {Zhang},\ and\ \citenamefont {Fu}}]{K-Ding2023_NC}%
  \BibitemOpen
  \bibfield  {author} {\bibinfo {author} {\bibfnamefont {K.}~\bibnamefont
  {Ding}}, \bibinfo {author} {\bibfnamefont {H.}~\bibnamefont {Ye}}, \bibinfo
  {author} {\bibfnamefont {C.}~\bibnamefont {Su}}, \bibinfo {author}
  {\bibfnamefont {Y.-A.}\ \bibnamefont {Xiong}}, \bibinfo {author}
  {\bibfnamefont {G.}~\bibnamefont {Du}}, \bibinfo {author} {\bibfnamefont
  {Y.-M.}\ \bibnamefont {You}}, \bibinfo {author} {\bibfnamefont {Z.-X.}\
  \bibnamefont {Zhang}}, \bibinfo {author} {\bibfnamefont {S.}~\bibnamefont
  {Dong}}, \bibinfo {author} {\bibfnamefont {Y.}~\bibnamefont {Zhang}}, \ and\
  \bibinfo {author} {\bibfnamefont {D.-W.}\ \bibnamefont {Fu}},\ }\href
  {\doibase 10.1038/s41467-023-38590-7} {\bibfield  {journal} {\bibinfo
  {journal} {Nat. Commun.}\ }\textbf {\bibinfo {volume} {14}},\ \bibinfo
  {pages} {2863} (\bibinfo {year} {2023})}\BibitemShut {NoStop}%
\bibitem [{\citenamefont {Lin}\ \emph {et~al.}(2025)\citenamefont {Lin},
  \citenamefont {Chai}, \citenamefont {Liu}, \citenamefont {Wang},
  \citenamefont {Jin}, \citenamefont {Yang}, \citenamefont {Gao}, \citenamefont
  {Hao}, \citenamefont {Li}, \citenamefont {Hou} \emph
  {et~al.}}]{Y-Lin2025_NC}%
  \BibitemOpen
  \bibfield  {author} {\bibinfo {author} {\bibfnamefont {Y.}~\bibnamefont
  {Lin}}, \bibinfo {author} {\bibfnamefont {C.}~\bibnamefont {Chai}}, \bibinfo
  {author} {\bibfnamefont {Z.}~\bibnamefont {Liu}}, \bibinfo {author}
  {\bibfnamefont {J.}~\bibnamefont {Wang}}, \bibinfo {author} {\bibfnamefont
  {S.}~\bibnamefont {Jin}}, \bibinfo {author} {\bibfnamefont {Y.}~\bibnamefont
  {Yang}}, \bibinfo {author} {\bibfnamefont {Y.}~\bibnamefont {Gao}}, \bibinfo
  {author} {\bibfnamefont {M.}~\bibnamefont {Hao}}, \bibinfo {author}
  {\bibfnamefont {X.}~\bibnamefont {Li}}, \bibinfo {author} {\bibfnamefont
  {Y.}~\bibnamefont {Hou}},  \emph {et~al.},\ }\href {\doibase
  10.1038/s41467-025-58914-z} {\bibfield  {journal} {\bibinfo  {journal} {Nat.
  Commun.}\ }\textbf {\bibinfo {volume} {16}},\ \bibinfo {pages} {4009}
  (\bibinfo {year} {2025})}\BibitemShut {NoStop}%
\bibitem [{\citenamefont {Zhao}\ \emph
  {et~al.}(2026{\natexlab{b}})\citenamefont {Zhao}, \citenamefont {Zhou},
  \citenamefont {Zhu}, \citenamefont {Chen}, \citenamefont {Li}, \citenamefont
  {Chen}, \citenamefont {Xu},\ and\ \citenamefont {Wang}}]{W-Zhao2026b}%
  \BibitemOpen
  \bibfield  {author} {\bibinfo {author} {\bibfnamefont {W.}~\bibnamefont
  {Zhao}}, \bibinfo {author} {\bibfnamefont {X.}~\bibnamefont {Zhou}}, \bibinfo
  {author} {\bibfnamefont {T.}~\bibnamefont {Zhu}}, \bibinfo {author}
  {\bibfnamefont {J.}~\bibnamefont {Chen}}, \bibinfo {author} {\bibfnamefont
  {H.}~\bibnamefont {Li}}, \bibinfo {author} {\bibfnamefont {J.}~\bibnamefont
  {Chen}}, \bibinfo {author} {\bibfnamefont {M.}~\bibnamefont {Xu}}, \ and\
  \bibinfo {author} {\bibfnamefont {W.}~\bibnamefont {Wang}},\ }\href {\doibase
  10.1002/advs.77147} {\bibfield  {journal} {\bibinfo  {journal} {Adv. Sci.}\
  ,\ \bibinfo {pages} {e77147}} (\bibinfo {year}
  {2026}{\natexlab{b}})}\BibitemShut {NoStop}%
\bibitem [{\citenamefont {Seki}\ \emph {et~al.}(2008)\citenamefont {Seki},
  \citenamefont {Onose},\ and\ \citenamefont {Tokura}}]{Seki2008}%
  \BibitemOpen
  \bibfield  {author} {\bibinfo {author} {\bibfnamefont {S.}~\bibnamefont
  {Seki}}, \bibinfo {author} {\bibfnamefont {Y.}~\bibnamefont {Onose}}, \ and\
  \bibinfo {author} {\bibfnamefont {Y.}~\bibnamefont {Tokura}},\ }\href
  {\doibase 10.1103/PhysRevLett.101.067204} {\bibfield  {journal} {\bibinfo
  {journal} {Phys. Rev. Lett.}\ }\textbf {\bibinfo {volume} {101}},\ \bibinfo
  {pages} {067204} (\bibinfo {year} {2008})}\BibitemShut {NoStop}%
\bibitem [{\citenamefont {T{\'o}th}\ \emph {et~al.}(2016)\citenamefont
  {T{\'o}th}, \citenamefont {Wehinger}, \citenamefont {Rolfs}, \citenamefont
  {Birol}, \citenamefont {Stuhr}, \citenamefont {Takatsu}, \citenamefont
  {Kimura}, \citenamefont {Kimura}, \citenamefont {R{\o}nnow},\ and\
  \citenamefont {R{\"u}egg}}]{Toth2016}%
  \BibitemOpen
  \bibfield  {author} {\bibinfo {author} {\bibfnamefont {S.}~\bibnamefont
  {T{\'o}th}}, \bibinfo {author} {\bibfnamefont {B.}~\bibnamefont {Wehinger}},
  \bibinfo {author} {\bibfnamefont {K.}~\bibnamefont {Rolfs}}, \bibinfo
  {author} {\bibfnamefont {T.}~\bibnamefont {Birol}}, \bibinfo {author}
  {\bibfnamefont {U.}~\bibnamefont {Stuhr}}, \bibinfo {author} {\bibfnamefont
  {H.}~\bibnamefont {Takatsu}}, \bibinfo {author} {\bibfnamefont
  {K.}~\bibnamefont {Kimura}}, \bibinfo {author} {\bibfnamefont
  {T.}~\bibnamefont {Kimura}}, \bibinfo {author} {\bibfnamefont {H.~M.}\
  \bibnamefont {R{\o}nnow}}, \ and\ \bibinfo {author} {\bibfnamefont
  {C.}~\bibnamefont {R{\"u}egg}},\ }\href {\doibase 10.1038/ncomms13547}
  {\bibfield  {journal} {\bibinfo  {journal} {Nat. commun.}\ }\textbf {\bibinfo
  {volume} {7}},\ \bibinfo {pages} {13547} (\bibinfo {year}
  {2016})}\BibitemShut {NoStop}%
\bibitem [{\citenamefont {Alexander}\ \emph {et~al.}(2007)\citenamefont
  {Alexander}, \citenamefont {B{\"u}ttgen}, \citenamefont {Nath}, \citenamefont
  {Mahajan},\ and\ \citenamefont {Loidl}}]{Alexander2007}%
  \BibitemOpen
  \bibfield  {author} {\bibinfo {author} {\bibfnamefont {L.~K.}\ \bibnamefont
  {Alexander}}, \bibinfo {author} {\bibfnamefont {N.}~\bibnamefont
  {B{\"u}ttgen}}, \bibinfo {author} {\bibfnamefont {R.}~\bibnamefont {Nath}},
  \bibinfo {author} {\bibfnamefont {A.~V.}\ \bibnamefont {Mahajan}}, \ and\
  \bibinfo {author} {\bibfnamefont {A.}~\bibnamefont {Loidl}},\ }\href
  {\doibase 10.1103/PhysRevB.76.064429} {\bibfield  {journal} {\bibinfo
  {journal} {Phys. Rev. B}\ }\textbf {\bibinfo {volume} {76}},\ \bibinfo
  {pages} {064429} (\bibinfo {year} {2007})}\BibitemShut {NoStop}%
\bibitem [{\citenamefont {Liu}\ \emph {et~al.}(2024)\citenamefont {Liu},
  \citenamefont {Ren},\ and\ \citenamefont {Picozzi}}]{C-Liu2024_PRL}%
  \BibitemOpen
  \bibfield  {author} {\bibinfo {author} {\bibfnamefont {C.}~\bibnamefont
  {Liu}}, \bibinfo {author} {\bibfnamefont {W.}~\bibnamefont {Ren}}, \ and\
  \bibinfo {author} {\bibfnamefont {S.}~\bibnamefont {Picozzi}},\ }\href
  {\doibase 10.1103/PhysRevLett.132.086802} {\bibfield  {journal} {\bibinfo
  {journal} {Phys. Rev. Lett.}\ }\textbf {\bibinfo {volume} {132}},\ \bibinfo
  {pages} {086802} (\bibinfo {year} {2024})}\BibitemShut {NoStop}%
\bibitem [{\citenamefont {Bl{\"o}chl}(1994)}]{Bloechl1994}%
  \BibitemOpen
  \bibfield  {author} {\bibinfo {author} {\bibfnamefont {P.~E.}\ \bibnamefont
  {Bl{\"o}chl}},\ }\href {\doibase 10.1103/physrevb.50.17953} {\bibfield
  {journal} {\bibinfo  {journal} {Phys. Rev. B}\ }\textbf {\bibinfo {volume}
  {50}},\ \bibinfo {pages} {17953} (\bibinfo {year} {1994})}\BibitemShut
  {NoStop}%
\bibitem [{\citenamefont {Kresse}\ and\ \citenamefont
  {Furthm{\"u}ller}(1996)}]{Kresse1996a}%
  \BibitemOpen
  \bibfield  {author} {\bibinfo {author} {\bibfnamefont {G.}~\bibnamefont
  {Kresse}}\ and\ \bibinfo {author} {\bibfnamefont {J.}~\bibnamefont
  {Furthm{\"u}ller}},\ }\href {\doibase 10.1016/0927-0256(96)00008-0}
  {\bibfield  {journal} {\bibinfo  {journal} {Comput. Mater. Sci.}\ }\textbf
  {\bibinfo {volume} {6}},\ \bibinfo {pages} {15} (\bibinfo {year}
  {1996})}\BibitemShut {NoStop}%
\bibitem [{\citenamefont {Perdew}\ \emph {et~al.}(1996)\citenamefont {Perdew},
  \citenamefont {Burke},\ and\ \citenamefont {Ernzerhof}}]{Perdew1996}%
  \BibitemOpen
  \bibfield  {author} {\bibinfo {author} {\bibfnamefont {J.~P.}\ \bibnamefont
  {Perdew}}, \bibinfo {author} {\bibfnamefont {K.}~\bibnamefont {Burke}}, \
  and\ \bibinfo {author} {\bibfnamefont {M.}~\bibnamefont {Ernzerhof}},\ }\href
  {\doibase 10.1103/physrevlett.77.3865} {\bibfield  {journal} {\bibinfo
  {journal} {Phys. Rev. Lett.}\ }\textbf {\bibinfo {volume} {77}},\ \bibinfo
  {pages} {3865} (\bibinfo {year} {1996})}\BibitemShut {NoStop}%
\bibitem [{\citenamefont {Gallego}\ \emph
  {et~al.}(2016{\natexlab{a}})\citenamefont {Gallego}, \citenamefont
  {Perez-Mato}, \citenamefont {Elcoro}, \citenamefont {Tasci}, \citenamefont
  {Hanson}, \citenamefont {Momma}, \citenamefont {Aroyo},\ and\ \citenamefont
  {Madariaga}}]{Gallego2016}%
  \BibitemOpen
  \bibfield  {author} {\bibinfo {author} {\bibfnamefont {S.~V.}\ \bibnamefont
  {Gallego}}, \bibinfo {author} {\bibfnamefont {J.~M.}\ \bibnamefont
  {Perez-Mato}}, \bibinfo {author} {\bibfnamefont {L.}~\bibnamefont {Elcoro}},
  \bibinfo {author} {\bibfnamefont {E.~S.}\ \bibnamefont {Tasci}}, \bibinfo
  {author} {\bibfnamefont {R.~M.}\ \bibnamefont {Hanson}}, \bibinfo {author}
  {\bibfnamefont {K.}~\bibnamefont {Momma}}, \bibinfo {author} {\bibfnamefont
  {M.~I.}\ \bibnamefont {Aroyo}}, \ and\ \bibinfo {author} {\bibfnamefont
  {G.}~\bibnamefont {Madariaga}},\ }\href {\doibase 10.1107/S1600576716012863}
  {\bibfield  {journal} {\bibinfo  {journal} {Applied Crystallography}\
  }\textbf {\bibinfo {volume} {49}},\ \bibinfo {pages} {1750} (\bibinfo {year}
  {2016}{\natexlab{a}})}\BibitemShut {NoStop}%
\bibitem [{\citenamefont {Gallego}\ \emph
  {et~al.}(2016{\natexlab{b}})\citenamefont {Gallego}, \citenamefont
  {Perez-Mato}, \citenamefont {Elcoro}, \citenamefont {Tasci}, \citenamefont
  {Hanson}, \citenamefont {Aroyo},\ and\ \citenamefont
  {Madariaga}}]{Gallego2016b}%
  \BibitemOpen
  \bibfield  {author} {\bibinfo {author} {\bibfnamefont {S.~V.}\ \bibnamefont
  {Gallego}}, \bibinfo {author} {\bibfnamefont {J.~M.}\ \bibnamefont
  {Perez-Mato}}, \bibinfo {author} {\bibfnamefont {L.}~\bibnamefont {Elcoro}},
  \bibinfo {author} {\bibfnamefont {E.~S.}\ \bibnamefont {Tasci}}, \bibinfo
  {author} {\bibfnamefont {R.~M.}\ \bibnamefont {Hanson}}, \bibinfo {author}
  {\bibfnamefont {M.~I.}\ \bibnamefont {Aroyo}}, \ and\ \bibinfo {author}
  {\bibfnamefont {G.}~\bibnamefont {Madariaga}},\ }\href {\doibase
  10.1107/S1600576716015491} {\bibfield  {journal} {\bibinfo  {journal}
  {Applied Crystallography}\ }\textbf {\bibinfo {volume} {49}},\ \bibinfo
  {pages} {1941} (\bibinfo {year} {2016}{\natexlab{b}})}\BibitemShut {NoStop}%
\bibitem [{\citenamefont {{Cambridge Crystallographic Data
  Centre}}()}]{CCDC2026}%
  \BibitemOpen
  \bibfield  {author} {\bibinfo {author} {\bibnamefont {{Cambridge
  Crystallographic Data Centre}}},\ }\href@noop {} {}\bibinfo {howpublished}
  {\url{https://www.ccdc.cam.ac.uk/structures/}},\ \bibinfo {note} {accessed:
  June 2026}\BibitemShut {NoStop}%
\bibitem [{\citenamefont {Grimme}\ \emph {et~al.}(2010)\citenamefont {Grimme},
  \citenamefont {Antony}, \citenamefont {Ehrlich},\ and\ \citenamefont
  {Krieg}}]{Grimme2010}%
  \BibitemOpen
  \bibfield  {author} {\bibinfo {author} {\bibfnamefont {S.}~\bibnamefont
  {Grimme}}, \bibinfo {author} {\bibfnamefont {J.}~\bibnamefont {Antony}},
  \bibinfo {author} {\bibfnamefont {S.}~\bibnamefont {Ehrlich}}, \ and\
  \bibinfo {author} {\bibfnamefont {H.}~\bibnamefont {Krieg}},\ }\href
  {\doibase 10.1063/1.3382344} {\bibfield  {journal} {\bibinfo  {journal} {J.
  Chem. Phys.}\ }\textbf {\bibinfo {volume} {132}},\ \bibinfo {pages} {154104}
  (\bibinfo {year} {2010})}\BibitemShut {NoStop}%
\bibitem [{\citenamefont {Grimme}\ \emph {et~al.}(2011)\citenamefont {Grimme},
  \citenamefont {Ehrlich},\ and\ \citenamefont {Goerigk}}]{Grimme2011}%
  \BibitemOpen
  \bibfield  {author} {\bibinfo {author} {\bibfnamefont {S.}~\bibnamefont
  {Grimme}}, \bibinfo {author} {\bibfnamefont {S.}~\bibnamefont {Ehrlich}}, \
  and\ \bibinfo {author} {\bibfnamefont {L.}~\bibnamefont {Goerigk}},\ }\href
  {\doibase 10.1002/jcc.21759} {\bibfield  {journal} {\bibinfo  {journal} {J.
  Comput. Chem.}\ }\textbf {\bibinfo {volume} {32}},\ \bibinfo {pages} {1456}
  (\bibinfo {year} {2011})}\BibitemShut {NoStop}%
\bibitem [{\citenamefont {Dudarev}\ \emph {et~al.}(1998)\citenamefont
  {Dudarev}, \citenamefont {Botton}, \citenamefont {Savrasov}, \citenamefont
  {Humphreys},\ and\ \citenamefont {Sutton}}]{Dudarev1998}%
  \BibitemOpen
  \bibfield  {author} {\bibinfo {author} {\bibfnamefont {S.~L.}\ \bibnamefont
  {Dudarev}}, \bibinfo {author} {\bibfnamefont {G.~A.}\ \bibnamefont {Botton}},
  \bibinfo {author} {\bibfnamefont {S.~Y.}\ \bibnamefont {Savrasov}}, \bibinfo
  {author} {\bibfnamefont {C.~J.}\ \bibnamefont {Humphreys}}, \ and\ \bibinfo
  {author} {\bibfnamefont {A.~P.}\ \bibnamefont {Sutton}},\ }\href {\doibase
  10.1103/PhysRevB.57.1505} {\bibfield  {journal} {\bibinfo  {journal} {Phys.
  Rev. B}\ }\textbf {\bibinfo {volume} {57}},\ \bibinfo {pages} {1505}
  (\bibinfo {year} {1998})}\BibitemShut {NoStop}%
\bibitem [{\citenamefont {Liechtenstein}\ \emph {et~al.}(1995)\citenamefont
  {Liechtenstein}, \citenamefont {Anisimov},\ and\ \citenamefont
  {Zaanen}}]{Liechtenstein1995}%
  \BibitemOpen
  \bibfield  {author} {\bibinfo {author} {\bibfnamefont {A.~I.}\ \bibnamefont
  {Liechtenstein}}, \bibinfo {author} {\bibfnamefont {V.~I.}\ \bibnamefont
  {Anisimov}}, \ and\ \bibinfo {author} {\bibfnamefont {J.}~\bibnamefont
  {Zaanen}},\ }\href {\doibase 10.1103/PhysRevB.52.R5467} {\bibfield  {journal}
  {\bibinfo  {journal} {Phys. Rev. B}\ }\textbf {\bibinfo {volume} {52}},\
  \bibinfo {pages} {R5467} (\bibinfo {year} {1995})}\BibitemShut {NoStop}%
\bibitem [{\citenamefont {King-Smith}\ and\ \citenamefont
  {Vanderbilt}(1993)}]{Smith1993}%
  \BibitemOpen
  \bibfield  {author} {\bibinfo {author} {\bibfnamefont {R.~D.}\ \bibnamefont
  {King-Smith}}\ and\ \bibinfo {author} {\bibfnamefont {D.}~\bibnamefont
  {Vanderbilt}},\ }\href {\doibase 10.1103/PhysRevB.47.1651} {\bibfield
  {journal} {\bibinfo  {journal} {Phys. Rev. B}\ }\textbf {\bibinfo {volume}
  {47}},\ \bibinfo {pages} {1651(R)} (\bibinfo {year} {1993})}\BibitemShut
  {NoStop}%
\bibitem [{\citenamefont {Mostofi}\ \emph {et~al.}(2008)\citenamefont
  {Mostofi}, \citenamefont {Yates}, \citenamefont {Lee}, \citenamefont {Souza},
  \citenamefont {Vanderbilt},\ and\ \citenamefont {Marzari}}]{Mostofi2008}%
  \BibitemOpen
  \bibfield  {author} {\bibinfo {author} {\bibfnamefont {A.~A.}\ \bibnamefont
  {Mostofi}}, \bibinfo {author} {\bibfnamefont {J.~R.}\ \bibnamefont {Yates}},
  \bibinfo {author} {\bibfnamefont {Y.-S.}\ \bibnamefont {Lee}}, \bibinfo
  {author} {\bibfnamefont {I.}~\bibnamefont {Souza}}, \bibinfo {author}
  {\bibfnamefont {D.}~\bibnamefont {Vanderbilt}}, \ and\ \bibinfo {author}
  {\bibfnamefont {N.}~\bibnamefont {Marzari}},\ }\href {\doibase
  10.1016/j.cpc.2007.11.016} {\bibfield  {journal} {\bibinfo  {journal}
  {Comput. Phys. Commun.}\ }\textbf {\bibinfo {volume} {178}},\ \bibinfo
  {pages} {685} (\bibinfo {year} {2008})}\BibitemShut {NoStop}%
\bibitem [{\citenamefont {Yu}\ \emph {et~al.}(2026{\natexlab{b}})\citenamefont
  {Yu}, \citenamefont {Chen}, \citenamefont {Zhu}, \citenamefont {Li},
  \citenamefont {Xiong}, \citenamefont {Li}, \citenamefont {Liu},\ and\
  \citenamefont {Liu}}]{YT-Yu2026_NSR}%
  \BibitemOpen
  \bibfield  {author} {\bibinfo {author} {\bibfnamefont {Y.}~\bibnamefont
  {Yu}}, \bibinfo {author} {\bibfnamefont {X.}~\bibnamefont {Chen}}, \bibinfo
  {author} {\bibfnamefont {Y.}~\bibnamefont {Zhu}}, \bibinfo {author}
  {\bibfnamefont {Y.}~\bibnamefont {Li}}, \bibinfo {author} {\bibfnamefont
  {R.}~\bibnamefont {Xiong}}, \bibinfo {author} {\bibfnamefont
  {J.}~\bibnamefont {Li}}, \bibinfo {author} {\bibfnamefont {Y.}~\bibnamefont
  {Liu}}, \ and\ \bibinfo {author} {\bibfnamefont {Q.}~\bibnamefont {Liu}},\
  }\href {\doibase 10.1093/nsr/nwag614} {\bibfield  {journal} {\bibinfo
  {journal} {Nat. Sci. Rev.}\ ,\ \bibinfo {pages} {nwag614}} (\bibinfo {year}
  {2026}{\natexlab{b}})}\BibitemShut {NoStop}%
\bibitem [{\citenamefont {Stokes}\ \emph {et~al.}()\citenamefont {Stokes},
  \citenamefont {Hatch},\ and\ \citenamefont {Campbell}}]{Stokes}%
  \BibitemOpen
  \bibfield  {author} {\bibinfo {author} {\bibfnamefont {H.~T.}\ \bibnamefont
  {Stokes}}, \bibinfo {author} {\bibfnamefont {D.~M.}\ \bibnamefont {Hatch}}, \
  and\ \bibinfo {author} {\bibfnamefont {B.~J.}\ \bibnamefont {Campbell}},\
  }\href {http://stokes.byu.edu/iso/isotropy.php} {\bibinfo  {journal}
  {ISOTROPY Software Suite}\ }\BibitemShut {NoStop}%
\bibitem [{\citenamefont {Stokes}\ and\ \citenamefont
  {Hatch}(2005)}]{Stokes2005}%
  \BibitemOpen
\bibfield  {journal} {  }\bibfield  {author} {\bibinfo {author} {\bibfnamefont
  {H.~T.}\ \bibnamefont {Stokes}}\ and\ \bibinfo {author} {\bibfnamefont
  {D.~M.}\ \bibnamefont {Hatch}},\ }\href
  {https://doi.org/10.1107/S0021889804031528} {\bibfield  {journal} {\bibinfo
  {journal} {J. Appl. Cryst}\ }\textbf {\bibinfo {volume} {38}},\ \bibinfo
  {pages} {237} (\bibinfo {year} {2005})}\BibitemShut {NoStop}%
\bibitem [{\citenamefont {Depmeier}(1977)}]{Depmeier1977}%
  \BibitemOpen
  \bibfield  {author} {\bibinfo {author} {\bibfnamefont {W.}~\bibnamefont
  {Depmeier}},\ }\href {\doibase 10.1107/S0567740877011911} {\bibfield
  {journal} {\bibinfo  {journal} {Acta Cryst.}\ }\textbf {\bibinfo {volume}
  {33}},\ \bibinfo {pages} {3713} (\bibinfo {year} {1977})}\BibitemShut
  {NoStop}%
\bibitem [{\citenamefont {Lu}\ and\ \citenamefont {Dahn}(2002)}]{ZH-Lu2002}%
  \BibitemOpen
  \bibfield  {author} {\bibinfo {author} {\bibfnamefont {Z.}~\bibnamefont
  {Lu}}\ and\ \bibinfo {author} {\bibfnamefont {J.}~\bibnamefont {Dahn}},\
  }\href {\doibase 10.1149/1.1513557} {\bibfield  {journal} {\bibinfo
  {journal} {Journal of the Electrochemical Society}\ }\textbf {\bibinfo
  {volume} {149}},\ \bibinfo {pages} {A1454} (\bibinfo {year}
  {2002})}\BibitemShut {NoStop}%
\end{thebibliography}
%

\clearpage
\onecolumngrid
\section{End Matter}\label{sec:endmatter}
\vspace{4pt}

\textit{Symmetry constraints on the leading spin textures in CrO$_2$.---}Beyond the inversion-related constraints discussed in the main text, additional spin-space symmetries determine the leading wave character of the noncollinear spin textures. In 1 L, the spin-translation symmetry $[C_{3x}\Vert t]$ restricts the allowed spin polarization to $s_x$, while the spin-preserving spatial rotation $[1\Vert C_{3z}t]$ excludes linear odd-parity terms, yielding a leading cubic $f$-wave texture. In 2 L, the coupled symmetry $[C_{3x}\Vert C_{3z}t]$ forbids momentum-independent spin-dependent terms in the $yz$ plane. Combined with inversion-enforced even momentum parity, this allows a leading quadratic $d$-wave texture. For three or more layers, the threefold constraint is absent, and a momentum independent $s_z$ channel is symmetry allowed. Their prescribed zero-moment configurations therefore belong to the noncollinear compensated-ferrimagnetic class with a symmetry-allowed $s$-wave channel, although magnetic compensation is not enforced by their spin groups. In the bulk whose magnetic unit cell contains 6 layers, the additional spin translation \([C_{2z}\Vert t_z]\) suppresses both \(s_x\) and \(s_y\), leaving only even-parity \(s_z\). A finite six-layer slab lacks this translation because it does not preserve the slab boundaries, so its allowed spin components need not coincide with those of the bulk. The symmetry-allowed spin components and leading wave characters are summarized as in Tab.~\ref{tab:lp-one-six-bulk}.

\begin{table}[!ht]
\caption{
Symmetry classification of the prescribed magnetic configurations in slabs and bulk structures. The table lists magnetic classes, representative spin-group operations, nonrelativistic spin-component constraints, the lowest-order symmetry-allowed spin-splitting channels, and polarization components permitted without and with SOC. Spin parity and wave character are nonrelativistic. Odd and even denote momentum parity; $0$ denotes a forbidden component, and a dash denotes the absence of spin splitting. Translations are fractional coordinates of each input magnetic cell: $t_x=(1/2,0,0)$, $t_z=(0,0,1/2)$, $t_{xy}=(1/2,1/2,0)$, $t_{xz}=(1/2,0,1/2)$, and $t$ for generic coordinates. For collinear states, $s_\parallel$ denotes the spin component along the ordered moment. For CoTeMoO$_6$ slabs, the SOC entry assumes a generic in-plane N\'eel angle. The effects of canting are discussed separately in the Supplemental Material. For bulk CrI$_2$, $\hat n$ lies in the $yz$ spin plane. }
\label{tab:lp-one-six-bulk}

\centering
\begingroup
\fontsize{9}{10.4}\selectfont
\setlength{\tabcolsep}{3pt}
\renewcommand{\arraystretch}{1.10}
\setlength{\heavyrulewidth}{0.8pt}
\setlength{\lightrulewidth}{0.4pt}
\setlength{\abovetopsep}{5pt}
\setlength{\aboverulesep}{3pt}
\setlength{\belowrulesep}{3pt}
\setlength{\belowbottomsep}{0pt}

\begin{tabular}{@{}c@{\hspace{7pt}}c@{\hspace{5pt}}c@{\hspace{7pt}}c@{\hspace{6pt}}ccc@{\hspace{7pt}}c@{\hspace{7pt}}cc@{}}
\toprule
\multirow{2}{*}{Material} & \multirow{2}{*}{Slab} & \multirow{2}{*}{Magnetic class} & \multirow{2}{*}{Key symmetries} & \multicolumn{3}{c}{Spin parity} & \multirow{2}{*}{Wave} & \multirow{2}{*}{$\mathbf P_{\rm noSOC}$} & \multirow{2}{*}{$\mathbf P_{\rm SOC}$} \\[-1pt]
& & & & $s_x$ & $s_y$ & $s_z$ & & & \\
\midrule

\multirow{7}{*}{CoTeMoO$_6$} & 1 L & AM & $[C_2\mathcal T\Vert1],\ [C_2\Vert C_{2x}t_{xy}],\ [C_2\Vert C_{2y}t_{xy}],\ [1\Vert C_{2z}]$ & \multicolumn{3}{c}{$s_\parallel \ \text{even}$} & $d$ & 0 & $P_z$ \\
& 2 L & fc-FiM & $[C_2\mathcal T\Vert1],\ [1\Vert C_{2x}t_{xy}],\ [1\Vert C_{2y}t_{xy}],\ [1\Vert C_{2z}]$ & \multicolumn{3}{c}{$s_\parallel \ \text{even}$} & $s$ & 0 & $P_z$ \\
& 3 L & AM & $[C_2\mathcal T\Vert1],\ [C_2\Vert C_{2x}t_{xy}],\ [C_2\Vert C_{2y}t_{xy}],\ [1\Vert C_{2z}]$ & \multicolumn{3}{c}{$s_\parallel \ \text{even}$} & $d$ & 0 & $P_z$ \\
& 4 L & fc-FiM & $[C_2\mathcal T\Vert1],\ [1\Vert C_{2x}t_{xy}],\ [1\Vert C_{2y}t_{xy}],\ [1\Vert C_{2z}]$ & \multicolumn{3}{c}{$s_\parallel \ \text{even}$} & $s$ & 0 & $P_z$ \\
& 5 L & AM & $[C_2\mathcal T\Vert1],\ [C_2\Vert C_{2x}t_{xy}],\ [C_2\Vert C_{2y}t_{xy}],\ [1\Vert C_{2z}]$ & \multicolumn{3}{c}{$s_\parallel \ \text{even}$} & $d$ & 0 & $P_z$ \\
& 6 L & fc-FiM & $[C_2\mathcal T\Vert1],\ [1\Vert C_{2x}t_{xy}],\ [1\Vert C_{2y}t_{xy}],\ [1\Vert C_{2z}]$ & \multicolumn{3}{c}{$s_\parallel \ \text{even}$} & $s$ & 0 & $P_z$ \\
& Bulk & AFM & $[C_2\mathcal T\Vert1],\ [\mathcal T\Vert t_z],\ [1\Vert C_{2y}t_{xy}],\ [1\Vert C_{2z}]$ & \multicolumn{3}{c}{degenerate} & -- & 0 & 0 \\

\midrule

\addlinespace[6pt]
\multirow{7}{*}{CrI$_2$} & 1 L & odd-parity & $[C_{2x}\Vert t_x],\ [\mathcal T\Vert t_x],\ [1\Vert C_{2x}t],\ [C_{2y}\Vert \mathcal It]$ & odd & 0 & 0 & $p$ & 0 & $P_x$ \\
& 2 L & odd-parity & $[C_{2x}\Vert t_x],\ [\mathcal T\Vert t_x]$ & odd & 0 & 0 & $p$ & any & any \\
& 3 L & odd-parity & $[C_{2x}\Vert t_x],\ [\mathcal T\Vert t_x]$ & odd & 0 & 0 & $p$ & any & any \\
& 4 L & odd-parity & $[C_{2x}\Vert t_x],\ [\mathcal T\Vert t_x]$ & odd & 0 & 0 & $p$ & any & any \\
& 5 L & odd-parity & $[C_{2x}\Vert t_x],\ [\mathcal T\Vert t_x]$ & odd & 0 & 0 & $p$ & any & any \\
& 6 L & odd-parity & $[C_{2x}\Vert t_x],\ [\mathcal T\Vert t_x]$ & odd & 0 & 0 & $p$ & any & any \\
& Bulk & odd-parity & $[C_{2x}\Vert t_x],\ [\mathcal T\Vert t_x],\ [C_{2\hat n}\Vert C_{2z}t_z]$ & odd & 0 & 0 & $p$ & $P_z$ & any \\

\midrule

\addlinespace[6pt]
\multirow{7}{*}{\shortstack[c]{(C$_2$H$_5$NH$_3$)$_2$\\{}[MnCl$_4$]}} & 1 L & AM & $[C_2\mathcal T\Vert1],\ [1\Vert\mathcal I],\ [C_2\Vert M_xt_{xy}],\ [C_2\Vert C_{2x}t_{xy}]$ & \multicolumn{3}{c}{$s_\parallel \ \text{even}$} & $d$ & 0 & 0 \\
& 2 L & Type IV & $[C_2\mathcal T\Vert1],\ [C_2\Vert M_xt_{xy}],\ [C_2\Vert M_zt_x]$ & \multicolumn{3}{c}{degenerate} & -- & $P_y$ & $P_y$ \\
& 3 L & AM & $[C_2\mathcal T\Vert1],\ [1\Vert\mathcal I],\ [C_2\Vert M_xt_{xy}],\ [C_2\Vert C_{2x}t_{xy}]$ & \multicolumn{3}{c}{$s_\parallel \ \text{even}$} & $d$ & 0 & 0 \\
& 4 L & Type IV & $[C_2\mathcal T\Vert1],\ [C_2\Vert M_xt_{xy}],\ [C_2\Vert M_zt_x]$ & \multicolumn{3}{c}{degenerate} & -- & $P_y$ & $P_y$ \\
& 5 L & AM & $[C_2\mathcal T\Vert1],\ [1\Vert\mathcal I],\ [C_2\Vert M_xt_{xy}],\ [C_2\Vert C_{2x}t_{xy}]$ & \multicolumn{3}{c}{$s_\parallel \ \text{even}$} & $d$ & 0 & 0 \\
& 6 L & Type IV & $[C_2\mathcal T\Vert1],\ [C_2\Vert M_xt_{xy}],\ [C_2\Vert M_zt_x]$ & \multicolumn{3}{c}{degenerate} & -- & $P_y$ & $P_y$ \\
& Bulk & AM & $[C_2\mathcal T\Vert1],\ [1\Vert\mathcal I],\ [C_2\Vert M_xt_{xy}],\ [C_2\Vert M_zt_{xz}]$ & \multicolumn{3}{c}{$s_\parallel \ \text{even}$} & $d$ & 0 & 0 \\

\midrule

\addlinespace[6pt]
\multirow{7}{*}{CrO$_2$} & 1 L & odd-parity & $[C_{2x}\mathcal T\Vert1],\ [C_{2z}\Vert\mathcal It],\ [C_{3x}\Vert t],\ [1\Vert C_{3z}t]$ & odd & 0 & 0 & $f$ & 0 & $P_x$ \\
& 2 L & even-parity & $[C_{2x}\mathcal T\Vert1],\ [1\Vert\mathcal It],\ [C_{3x}\Vert C_{3z}t]$ & 0 & even & even & $d$ & 0 & 0 \\
& 3 L & fc-FiM & $[C_{2x}\mathcal T\Vert1],\ [C_{2z}\Vert\mathcal It_z],\ [C_{2z}\Vert M_x]$ & odd & 0 & even & $s$ & 0 & $P_x$ \\
& 4 L & fc-FiM & $[C_{2x}\mathcal T\Vert1],\ [1\Vert\mathcal It],\ [C_{2z}\Vert M_x]$ & 0 & even & even & $s$ & 0 & 0 \\
& 5 L & fc-FiM & $[C_{2x}\mathcal T\Vert1],\ [C_{2z}\Vert\mathcal It],\ [C_{2z}\Vert M_x]$ & odd & 0 & even & $s$ & 0 & $P_x$ \\
& 6 L & fc-FiM & $[C_{2x}\mathcal T\Vert1],\ [1\Vert\mathcal It],\ [C_{2z}\Vert M_x]$ & 0 & even & even & $s$ & 0 & 0 \\
& Bulk & fc-FiM & $[C_{2x}\mathcal T\Vert1],\ [C_{2z}\Vert t_z],\ [1\Vert\mathcal I]$ & 0 & 0 & even & $s$ & 0 & 0 \\

\bottomrule
\end{tabular}
\endgroup
\end{table}

\clearpage
\twocolumngrid

\clearpage
\twocolumngrid

\end{document}